%% file: matter_fields.tex
\documentclass[11pt,a4paper]{article}
\pdfoutput=1
\usepackage{jheppub}  
\usepackage{amsfonts,amsbsy,amsmath,amssymb}
\usepackage{color}
\usepackage{graphicx}
\usepackage[colorinlistoftodos]{todonotes}
\usepackage{booktabs}
\usepackage{caption}
\usepackage{subcaption} 
\usepackage{multirow} 
\usepackage{algorithm}
\usepackage[noend]{algpseudocode}
\usepackage[section]{placeins}
\usepackage[normalem]{ulem}

\newcommand{\comment}[1]{}

\newcommand{\Tr}{\text{Tr}}

\newcommand{\be}{\begin{equation}}
\newcommand{\ee}{\end{equation}}
\newcommand{\ba}{\begin{array}}
\newcommand{\ea}{\end{array}}
\newcommand{\baa}{\begin{array}}
\newcommand{\eaa}{\end{array}}
\newcommand{\bea}{\begin{eqnarray}}
\newcommand{\eea}{\end{eqnarray}}

\newcommand{\hL}{\hat{L}}

\newcommand{\II}{\mathbb{I}}

\newcommand{\TR}{\mathrm{Tr}}

\newcommand{\tQ}{\tilde{Q}}
\newcommand{\tP}{\tilde{P}}
\newcommand{\tG}{\tilde{\Gamma}}
\newcommand{\V}{\mathcal{V}}
\newcommand{\KR}{\mathcal{K}_R}

\input{codes.tex}

\title{Extending large $N$ twisted volume reduction to the Veneziano limit, $\mathcal{N}=4$ super Yang-Mills and other theories}

\author[a,b]{Antonio Gonz\'alez-Arroyo,}

\affiliation[a]{Instituto de F\'{i}sica Te\'orica UAM-CSIC, Nicol\'as
  Cabrera 13-15, Universidad Aut\'onoma de Madrid, E-28049 Madrid, Spain}
\affiliation[b]{Departamento de F\'{i}sica Te\'orica, 
M\'odulo 15,  Universidad Aut\'onoma de Madrid, Cantoblanco, E-28049 Madrid, Spain}

\emailAdd{A.Gonzalez-Arroyo@pm.me}

\abstract{We show how to couple matter fields to the twisted
Eguchi-Kawai model. These matter fields can be fermionic or bosonic and
transform in any representation of the gauge group SU(N). The
construction involves a generalization of the familiar Bloch momentum.
We show that correlation functions of any number of fermion bilinears
carrying arbitrary momenta can be computed in the reduced model, with
spatial momentum entering through insertions of twist-eater matrices.
This gives access, directly at $N=\infty$, to dispersion relations, form
factors, couplings among mesons and resonance widths. We also construct a
reduced model for QCD in the Veneziano limit, with $N_f/N$ fixed. Its
fermion determinant coincides exactly with that of quarks propagating in a
box of size $(\sqrt{N})^4$. When $N_f$ is a multiple of $N$, it can be
interpreted as a one-point model with a combined colour-flavour twist.
The same construction applies to two-index representations, opening the
way to a test of orientifold planar equivalence. Finally, we show how to
apply twisted reduction to the supersymmetric lattice formulation of
$\mathcal{N}=4$ super Yang-Mills theory on the $A_4^*$ lattice,
preserving its exact lattice supersymmetry.
Our work extends previous ones regarding non-dynamical quarks in the
fundamental representation and dynamical ones in the adjoint.
}


\preprint{IFT-UAM/CSIC-26-181}

\begin{document}

\maketitle

\section{Introduction}
\input{introduction.tex}
\section{The twisted Eguchi-Kawai model}
\label{sec:tek}
\input{tek.tex}

\input{matter.tex}

\input{observables.tex}
\input{dynamical.tex}
\input{twoindex.tex}
\input{neq4.tex}
\input{conclusions.tex}
\input{acknowledgments.tex}
\input{appendixA.tex}
\input{appendix_dynamical.tex}
\input{appendix_observables.tex}
\input{appendix_neq4.tex}

\FloatBarrier

\bibliography{references}

\end{document}

%% file: codes.tex
\newcommand{\MESONS}{Gonzalez-Arroyo:2015bya}
\newcommand{ \TESTING}{Gonzalez-Arroyo:2014jta}
\newcommand{ \STRTENSNEW}{GonzalezArroyo:2012fx}
\newcommand{ \TEKFOUR}{GonzalezArroyo:2010ss}

\newcommand{ \STRTENSOLD}{GonzalezArroyo:1983pw}
\newcommand{ \TEKTHREE}{Aldazabal:1983ec}
\newcommand{ \TEKTWO}{GonzalezArroyo:1982hz}
\newcommand{ \TEKONE}{GonzalezArroyo:1982ub}
\newcommand{\TWISTTHREE}{tHooft:1981sps}
\newcommand{\TWISTTWO }{tHooft:1980kjq}
\newcommand{\TWISTONE}{tHooft:1979rtg}
\newcommand{ \LARGEN}{tHooft:1973alw}
\newcommand{ \EK}{Eguchi:1982nm}
\newcommand{\VOLINDTHREE}{Kovtun:2007py}
\newcommand{\VOLINDFOUR}{Unsal:2008ch}
\newcommand{\NARNEUREDCONT}{Narayanan:2003fc}

\newcommand{ \TWISTEATERSSONE}{Groeneveld:1980tt}
\newcommand{ \TWISTEATERSTWO}{Ambjorn:1980sm}
\newcommand{ \BALIMESONS}{Bali:2013kia}

\newcommand{\QEK}{Bhanot:1982sh}
\newcommand{\ADJOINT}{Gonzalez-Arroyo:2013bta}
\newcommand{\SUSYTEK}{Butti:2022sgy}
\newcommand{\PIPI}{Bonanno:2026gay}
\newcommand{\HERBERTNEW}{Neuberger:2020wpx}

%% file: introduction.tex
After the observation of Eguchi and Kawai~\cite{\EK} implying  the absence of
finite volume effects in gauge theories at large $N$ if certain
conditions hold,  an important
research activity has taken place over the years to implement this
idea and  extract its consequences and
applications~\cite{\QEK , Gross:1982at, \TEKONE, \TEKTWO, \TEKTHREE, \VOLINDTHREE,
\VOLINDFOUR, \HERBERTNEW}.  Some of the proposals  and methodologies are not necessarily alternative
to each other,  and can be used in conjunction. 

One of the main observations  is the role played by 
boundary conditions, which are certainly very relevant at small
volumes. Based on previous experience with the weak coupling behaviour
in small boxes~\cite{Gonzalez-Arroyo:1983osz} this author and Okawa proposed that
't~Hooft twisted boundary conditions~\cite{\TWISTONE, \TWISTTWO,
\TWISTTHREE} should help in
realizing the volume independence idea~\cite{\TEKONE}. This is so because
with suitably chosen fluxes, a subgroup of centre symmetry can be
preserved at weak coupling. This led to
the Twisted Eguchi-Kawai model~\cite{\TEKTWO}, a matrix model which is
proposed to be equivalent to  Yang-Mills theory at large $N$ in an
infinite  lattice. Recently this claim has been tested with very
precise calculations of lattice and continuum
observables~\cite{\TESTING, \STRTENSNEW}. 

Our goal in this paper is to extend the
idea to cover other large $N$ theories with matter fields coupled to
these gauge fields. This task has already been  addressed in the
literature in various papers. In particular, this affects the
class of theories having various flavours of fermions in
the adjoint representation, sometimes referred to as adjoint QCD. 
This class of theories is very
interesting since it includes supersymmetric and conformal theories
and possesses other fascinating properties~\cite{Cherman:2018mya}.
The
fermionic interactions help in preserving the centre symmetry, crucial for volume
independence to apply~\cite{\VOLINDTHREE}. However,  combining this
aspect with the use of twisted boundary conditions  is not only possible 
but also useful~\cite{Gonzalez-Arroyo:2013bta}
and provides a lattice model which can allow the non-perturbative
investigation of these theories. A particularly attractive case is
that of the reduced model of $\mathcal{N}=1$ supersymmetric
Yang-Mills~\cite{\SUSYTEK} which has allowed the
non-perturbative computation of the mass of the gluino-glue
bound state~\cite{Bonanno:2024onr}
and settled the issue of the value of its condensate at large $N$~\cite{Bonanno:2024bqg}.

In this paper we will consider fermions and scalars in arbitrary
representations. Those which are non-trivial for the centre of the
group seem to conflict with the twisted boundary conditions on a
finite box. This
difficulty can be circumvented with a different look at the problem 
which has  been used to derive a method for computing 
meson masses of fundamental quarks at large $N$~\cite{\MESONS}. 
Instead of thinking of the gauge fields as living in a finite volume,
we look at them as fields living in $\mathbb{R}^4$ but satisfying
periodicity properties modulo gauge transformations. This is certainly
the right way to look at the reduced model since it lives in a 1-point
box and all the relevant observables (like Wilson loops) extend well beyond it. 
With this in mind matter fields are then allowed to  live in an
infinite volume, creating no conflict with the boundary conditions.   
The propagation of the matter fields is then determined by the
covariant derivative in the representation in which these matter
fields are transforming. However, the periodicity of the background
gauge fields (modulo twisted matrices) greatly reduces the expression
of the propagator and of the gauge invariant bilinears. The
propagators depend on momenta which belong to a space that depends on the
representation in question. This is the equivalent of the Bloch momenta
describing the propagation of electrons in periodic materials. This
can be done both in the continuum and on the lattice, but here for
simplicity we will stick to the case of the lattice model.

To make our methodology computationally feasible one has necessarily
to work at large~\footnote{Values in excess of 1000 are easy to
achieve for the pure gauge case.} but finite $N$. Understanding the
nature of the finite $N$ corrections to the volume independence idea 
is crucial. The perturbative proof of reduction in Ref.~\cite{\TEKTWO}
gives us the clue to understand it. Indeed, at finite $N$ our model is
actually living in a finite box much larger than the 1-point box
defining the model but still finite. The volume turns out to be $N^2$
as colour degrees of freedom are traded for space-time ones. With our
favourite choice of twist, which is symmetric in all directions, the
4D model is living in an effective box of size $(\sqrt{N})^4$. Finite
$N$ corrections grow as the intrinsic size of the observable grows
compared with $N$. Thus, too small values of $N$ are useless. One must
achieve values of $\sqrt{N}$ which are of the typical 
lattice size used in ordinary simulations. This is actually possible
with applications carried out with  $N=17^2,\, 29^2,\,  37^2$. Thus,  within the
same level of approximation, it makes sense to restrict the matter
fields to the same effective volume. This is actually possible for all
representations and applies both for fermions and bosons.

Up to this level the reduced model should work without further
assumptions. In some cases, like for example for fermions in the
adjoint, one can still reduce the model to a sublattice which now
depends on the representation. For adjoint fermions it can be reduced all
the way to a single point, which in particular leads to the twisted reduced model of
Ref.~\cite{\ADJOINT}.

The general framework has several consequences allowing the
computation of many observables of the large $N$ theory. Until now most 
applications have involved the simplest case of QCD in the limit $N
\longrightarrow \infty$ with $N_f$ fixed~\cite{\MESONS,Perez:2020vbn,Bonanno:2025hzr,\PIPI,Bonanno:2026nty}. In this
paper we will show that within the same rationale the set of possible 
applications can be greatly increased. First of all, the class of 
possible observables is much larger allowing access to  dispersion relations, 
form factors, couplings among mesons and  the leading coefficients 
of resonance widths.  Second, the framework covers many more theories
with both scalars and fermions in different representations. We single
out some particularly interesting results. We provide 
a reduced model for large $N$ QCD in the Veneziano limit, in which $N_f/N$
is kept fixed and quark loops contribute at leading order. 
Its fermion
determinant coincides exactly with the one of quarks propagating in a box
of size $(\sqrt{N})^4$. For $N_f$ a multiple of $N$, it can also be
obtained by reducing the fermions to a single point with a combined
colour-flavour twist. 
Another result is that  the same construction applies to the
two-index symmetric and antisymmetric representations. This opens the way
to a non-perturbative test of orientifold planar equivalence at
$N=\infty$~\cite{Armoni:2003gp,Armoni:2003fb,Armoni:2004uu}. A very interesting implication of our methodology
is that it applies to theories with extended supersymmetry. Twisted
reduction of the lattice formulation of $\mathcal{N}=4$ super Yang-Mills
theory of Kaplan and \"Unsal~\cite{Kaplan:2005ta} preserving its exact
lattice supersymmetry was first considered by
\"Unsal~\cite{Unsal:2005us,Unsal:2008kx}, as a matrix regularization of
the theory in a finite box. Here we apply it to the $A_4^*$ formulation of
Refs.~\cite{Kaplan:2005ta,Catterall:2009it} with a twist preserving the
cyclic symmetry of the lattice, and interpret the resulting matrix model,
in the spirit of the TEK model, as describing the planar theory on the
infinite lattice.

The paper is organized as follows. In section~\ref{sec:tek} we review the
TEK model. Section~\ref{sec:matter} explains how to couple matter fields in
an arbitrary representation, and section~\ref{sec:kinetic} gives the form of
the kinetic terms. In section~\ref{sec:observables} we derive the formula
for correlation functions of fermion bilinears at arbitrary momenta and
discuss its applications. Section~\ref{sec:dynamical} is devoted to
dynamical fermions and section~\ref{sec:twoindex} to two-index
representations. In section~\ref{sec:neq4} we construct the reduced model
for $\mathcal{N}=4$ super Yang-Mills theory. We conclude in section~\ref{sec:conclusions}. Some
technical details are collected in the appendices.

%% file: tek.tex
The twisted Eguchi-Kawai model is a matrix model involving $d$ $SU(N)$ matrices
whose partition function is 
\be
\label{partfunc}
Z_{\mathrm{TEK}}= \prod_{\mu} \left( \int dU_\mu \right)\
e^{-S_{\mathrm{TEK}}} 
\ee
where the integral is over the Haar measure of the group and the
action is given by 
\be
S_{\mathrm{TEK}}=bN \sum_{\mu\ne \nu}\left( N- z_{\nu \mu} \Tr\left(U_\mu U_\nu
U_\mu^\dagger U_\nu^\dagger\right)\right)
\label{TEKaction}
\ee
Here $b$ is a real parameter which in the continuum limit corresponds
to the inverse of the 't~Hooft coupling $\lambda=g^2 N$. The factors
$z_{\nu \mu}=z^*_{\mu \nu}=\exp\{2 \pi i n_{\nu \mu}/N\}$ are
$N$th roots of unity. Thus, the integer-valued antisymmetric twist
tensor $n_{\nu \mu}$ is defined modulo $N$ and specifies the twist. 
Typically, we impose  conditions on $n_{\nu \mu}$ which in the 4
dimensional case are expressed by saying that the twist is orthogonal
and irreducible. In general, it can be rephrased by demanding that
there exist  zero action solutions which are unique modulo similarity
transformations and multiplication by elements of the centre. The
existence condition implies that there are  matrices $\Gamma_\mu$ such
that when we replace $U_\mu= \Gamma_\mu$ the action is zero. 
For that to happen the matrices
$\Gamma_\mu$ must satisfy
\be
\label{commrels}
\Gamma_\mu  \Gamma_\nu = e^{2 \pi i n_{\mu \nu}/N} \Gamma_\nu
\Gamma_\mu
\ee
It is clear that given one solution one can construct a new solution 
as follows:
\be
\label{comm_rels}
\Gamma_\mu  \longrightarrow z_\mu \Omega \Gamma_\mu \Omega^{-1} 
\ee
with $z_\mu\in\mathbb{Z}_N$.
Irreducibility then implies that all solutions are of this type. The
whole construction reminds us very much of the situation with Dirac gamma
matrices which happens to be a particular case. We refer the reader to
Ref.~\cite{Gonzalez-Arroyo:1997ugn} in which these properties are studied in general
and conditions on $n_{\mu \nu}$ deduced. 

In any case the set of valid twist tensors is not empty. One example
that is frequently used  is what we call symmetric twist,
corresponding to the case in which $N=\hat{L}^2$ with $\hat{L}$ an
integer. Then we can choose 
\be
\label{symmtwist}
n_{\mu \nu} = k \hat{L} \quad \mathrm{for} \ \nu>\mu 
\ee
with $k$ an integer coprime with $\hat{L}$. The Clifford algebra of
Dirac matrices corresponds to $\hat{L}=2$ and $k=1$.

The action $S_{\mathrm{TEK}}$ follows by contracting
to a point the Wilson action of ordinary lattice gauge theories in a finite box
with 't~Hooft twisted boundary conditions. These conditions imply that
when translating the gauge fields by one period in the $\mu$ direction
the link variables  are gauge transformed as follows
\be
V_\nu(n+\hat{\mu})= \Gamma_\mu V_\nu(n) \Gamma_\mu^\dagger
\ee
Thus, given the gauge field link at one point (say $n=0$) we can obtain its
value at any other point as follows 
\be
V_\nu(n) = \Gamma(\hat \gamma(n)) V_\nu(0) \Gamma^\dagger(\hat\gamma(n))
\ee
where $\Gamma(\hat\gamma(n))$ represents a product of $\Gamma_\mu$
matrices along a lattice path $\hat\gamma(n)$ joining the point at 0 with
the point at n. Which path is selected is irrelevant since
Eq.~\eqref{commrels} implies that choosing a different path would
change $\Gamma(\hat\gamma(n))$ by a phase. That is compensated by its
complex conjugate coming from $\Gamma^\dagger(\hat\gamma(n))$.
To simplify notation from now on we will label $\Gamma(n)$ the matrix
corresponding to our choice $\Gamma(\hat{\gamma}(n))$.

Now by defining $U_\mu=V_\mu(0)\Gamma_\mu$ and replacing it in Wilson
action we obtain the form  Eq.~\eqref{TEKaction}. It is important to
realize the difference between the gauge field $V_\mu(n)$ and the
auxiliary matrix $U_\mu$. Now suppose one considers a closed path
$\gamma$ starting and ending at $n=0$. The corresponding path ordered
exponential of the gauge field along the path, which we label
$V(\gamma)$, is obtained as the ordered product of the $V_\mu(m)$ along the path.
If we replace the links $V_\mu(m)= \Gamma(m) U_\mu
\Gamma^\dagger_\mu  \Gamma^\dagger(m)$, we find 
\be
V(\gamma) = Z(\gamma) U(\gamma) 
\ee
where $U(\gamma)$ is the equivalent ordered product of the $U_\mu$
along the path and $Z(\gamma)$ is an element of $\mathbb{Z}_N$ (an $N$th root of
unity). Notice that the $U_\mu$ have no space-time label, so that
$U(\gamma)$ is dictated by the sequence of directions defining the
path. The value of $Z(\gamma)$ amounts to the product of $z^*_{\mu
\nu}$ for all plaquettes defining a surface with boundary $\gamma$.
Its value does not depend on the surface chosen. Notice, that if one
takes $\gamma$ to be a plaquette, one obtains the corresponding
contribution to   the action~\eqref{TEKaction}. 
One can derive another  formula for $Z(\gamma)$ by considering the
limit of zero coupling ($b \longrightarrow  \infty$). In this case all
path-ordered exponentials around a closed path should be the identity
matrix. In that limit the action is dominated by the zero-action
solutions $U_\mu=\Gamma_\mu$. Hence, one has 
\be
 Z^*(\gamma) = \frac{1}{N}\TR(\Gamma(\gamma))
\ee
where $\Gamma(\gamma)$ is obtained by the ordered product of the
$\Gamma_\mu$ matrices along the path.

The interest of the TEK model follows from large $N$ volume independence which
asserts that in the large $N$ limit the expectation values of Wilson
loops in the model coincide with those obtained on an infinite
lattice. According to our previous explanations if we consider a 
closed path $\gamma$, its corresponding Wilson loop
expectation value $W(\gamma)$ at
infinite volume and infinite $N$ is given by 
\be
\label{Vformula}
W(\gamma) = \lim_{N \longrightarrow  \infty}  \frac{Z(\gamma)}{N} \langle \TR
(U(\gamma))
\rangle_{\mathrm{TEK}}
\ee
Although the  left-hand side of the equation are functions
of closed paths on an infinite lattice, because of translation
invariance, the result only depends on the sequence of oriented
indices describing the path (modulo cyclic transformations). This is   
also the case for the right-hand side in which spatial labelling has
disappeared altogether. This somehow represents an implementation of
the idea of the master field. 

The validity of Eq.~\eqref{Vformula} has been tested with a variety of
methods. The original proof of Eguchi and Kawai~\cite{\EK} was based upon loop
equations~\cite{Makeenko:1979pb} and hence non-perturbative in nature.
However, the proof depends on the realization of centre symmetry which
invalidates the reduction with ordinary periodic boundary conditions. 
In Ref.~\cite{\TEKONE} it was shown that the proof is also valid
for twisted boundary conditions. This, together with an appropriate
choice of the twist tensor preserves enough centre symmetry to
validate the proof to all orders of perturbation
theory~\cite{\TEKTWO,\TEKTHREE}. At the non-perturbative level one should
check the validity of centre-symmetry invariance. Around 2003--2007 several papers~\cite{Ishikawa:2003,Bietenholz:2006cz,Teper:2006sp,Azeyanagi:2007su} cast doubts on this invariance at large enough $N$ 
($N>100$). However, it was later shown~\cite{\TEKFOUR} that the problems can be
avoided by taking an appropriate sequence of twists when taking the
large $N$ limit. Then different studies showed that  the required
symmetry conditions to validate the Eguchi-Kawai proof hold well beyond
$N=1000$~\cite{\TEKFOUR,\TESTING}. Furthermore, a direct test of Eq.~\eqref{Vformula} by
computing both sides of the equation showed its validity to within the
numerical precision of the determination which in some cases reached 5
significant digits~\cite{\TESTING}. 

Apart from the interest of the TEK model as a working example of a
system with an emergent space-time, it provides an effective way to
compute observables of large $N$ gauge theories. Since numerical
determinations are necessarily performed at large but finite $N$, it is
crucial to understand the size and nature of the finite $N$ corrections to
Eq.~\eqref{Vformula}. This is what allows the use of the TEK model as a
method with quantifiable and systematically improvable errors, matching
the standards of present-day lattice gauge theory simulations. The finite
$N$ corrections are of a different nature than those of the ordinary
theory. They are equivalent to those of a lattice gauge theory formulated
on a non-commutative torus of linear size
$\sqrt{N}$~\cite{GonzalezArroyo:1983ac,Eguchi:1982ta,Connes:1997cr,
Douglas:2001ba,Ambjorn:1999ts,Ambjorn:2000nb,Ambjorn:2000cs}. Indeed, the
continuum version of twisted reduction, formulated in
Ref.~\cite{GonzalezArroyo:1983ac}, leads to a field theory on a
non-commutative space. The connection was later used in the opposite
direction by Ambj{\o}rn and collaborators, who took the TEK model as a
lattice discretization of continuum non-commutative gauge
theories~\cite{Ambjorn:1999ts,Ambjorn:2000nb,Ambjorn:2000cs}. Furthermore,
for certain values of the non-commutativity parameter, gauge theory on the
non-commutative torus is Morita equivalent to an ordinary gauge theory on
a torus with 't~Hooft twisted boundary
conditions~\cite{Schwarz:1998qj,AlvarezGaume:2001tv}. In this language, the
planar sector of the TEK model is exactly equivalent to a theory on a
lattice of linear size $\sqrt{N}$, so that the leading finite $N$
corrections take the form of finite volume effects. Additional
corrections arise from the non-planar sector. Their size depends on the
choice of twist, even in perturbation
theory~\cite{Perez:2017jyq,Bribian:2019ybc}, and can be reduced with
appropriate choices of the twist fluxes. In some systems an optimal large
$N$ sequence associated with the Fibonacci sequence has been
proposed~\cite{Chamizo:2016msz}. All this has allowed the computation of
quantities such as the string tension~\cite{\STRTENSOLD,\STRTENSNEW}, the fundamental
meson spectrum~\cite{\MESONS,Perez:2020vbn,Bonanno:2025hzr} and
others~\cite{GarciaPerez:2014azn,Butti:2023hfp,\PIPI}. These same
properties apply to the extensions discussed in this paper.

%% file: matter.tex
\section{Coupling matter fields}
\label{sec:matter}
Now let us couple matter fields either bosonic or fermionic. In a
first approximation we do not impose any condition on the matter
fields. In order to construct the kinetic term all we need is the
parallel transporter, from which we can construct  the covariant 
derivative. Now suppose
that the matter field  transforms according to the representation $R$ of the
$SU(N)$ group, then the parallel transporter along the $\mu$ direction
is given by
\be
\delta^R_\mu( n,  m) = \delta(m,n+\hat{\mu})V^R_\mu (n)=
\delta(m,n+\hat{\mu})   \Gamma^R(n) U^R_\mu
\Gamma_\mu^{ R \dagger} \Gamma^{R \dagger}(n)
\ee
where $n$ and $m$ are lattice points and we use the notation $V^R$ to
express the group element $V$ in representation $R$. We use the
standard notation $\hat{\mu}$ to stand for the unit vector in the $\mu$
direction.
By gauge transforming the matter fields as follows  $\Psi(n)=\Gamma^R(n)
\chi (n) $, the parallel transporter simplifies to become 
\be
\delta^R_\mu( n,  m) = \delta(m,n+\hat{\mu}) U^R_\mu e^{i \KR \omega_\mu(n)}
\ee
where  $\KR$ is the $N$-ality of the representation
 ($\KR=1$ for the fundamental representation and $\KR=0$ for the
 adjoint) and $e^{i \KR \omega_\mu(n)}$ is a phase defined as follows. 
\be
\label{defomega}
 e^{i \KR \omega_\mu(n)}\II = \Gamma_\mu^{ R  \dagger} \Gamma^{ R \dagger}(n)
 \Gamma^R(n+\mu) 
 \ee
 Notice that $\omega_\mu(n)$ can be deduced from the previous
 expression in the fundamental representation. 
The interesting thing is that we can transfer the phase factor either
to the spatial degrees of freedom or to the flavour degrees of
freedom. Using the first choice, we can define a  new
matrix $\tilde{\Gamma}_\mu$ acting on the space-time degrees of
freedom as follows
\be
\label{tildegamma}
\left(\tilde{\Gamma}^R_\mu\right)_{nm}\equiv\tilde{\Gamma}^R_\mu(n,m)= \delta(m,n+\hat{\mu})  e^{i \KR \omega_\mu(n)}
\ee
Then we can write 
\be 
\delta^R_\mu= U^R_\mu \otimes \tilde{\Gamma}^R_\mu  
\ee
If the matter fields have additional degrees of freedom (flavour,
spinor) they will appear as additional tensor products with the unit
matrix in these spaces. 

Now let us compute the product of two $\tilde{\Gamma}^R_\mu$ matrices.
We get 
\be
\label{spacecomm}
\left( \tilde{\Gamma}^R_\mu \tilde{\Gamma}^R_\nu \right)_{n m}=
\delta(m,n+\hat{\mu}+\hat{\nu})  e^{i \KR (\omega_\mu(n)+ 
\omega_\nu(n+\hat{\mu}))} =  e^{i
\KR \tilde\delta_{\mu \nu}(n)} \left( \tilde{\Gamma}^R_\nu \tilde{\Gamma}^R_\mu
\right)_{n m}
\ee
where 
\be
\tilde\delta_{\mu \nu}(n) = 
(\Delta_\mu\omega_\nu(n)-\Delta_\nu\omega_\mu(n))
\ee
where $\Delta_\mu\phi(n)=\phi(n+\mu)-\phi(n)$ is the discrete forward
derivative. 
This phase can be computed using the definition of $\omega_\mu(n)$ in
the fundamental representation, Eq.~\eqref{defomega}, which can be
rewritten as $\Gamma^\dagger(n)\Gamma(n+\hat\mu)=e^{i\omega_\mu(n)}\Gamma_\mu$.
Applying it twice one gets
\be
\Gamma^\dagger(n)\Gamma(n+\hat\mu+\hat\nu)=e^{i(\omega_\mu(n)+
\omega_\nu(n+\hat\mu))}\,\Gamma_\mu\Gamma_\nu=e^{i(\omega_\nu(n)+
\omega_\mu(n+\hat\nu))}\,\Gamma_\nu\Gamma_\mu
\ee
Comparing with the commutation relations~\eqref{commrels} we obtain
\be
 \tilde \delta_{\mu \nu} = -\frac{2\pi n_{\mu \nu}}{N}
\ee
independently of $n$. Hence, the matrices $\tilde\Gamma^R_\mu$ satisfy the
twist algebra with twist tensor $-\KR n_{\mu\nu}$.
Notice that in the case of the fundamental representation the
$\tilde{\Gamma}^R_\mu$ satisfy the same commutation relations as
$\Gamma^T_\mu$ or $\Gamma_\mu^*$.

Up to now we have not introduced any conditions or
restrictions on the space-time volume of the matter fields. For
example, it is possible to consider that the matter fields live in an
infinite lattice. However, taking into account that gauge fields can
be considered to be living in a lattice of an effective volume $N^2$, 
one can also impose that the matter fields live in a finite lattice of 
volume $\V$. Hence, $\tilde{\Gamma}^R_\mu$ becomes a $\V\times\V$ matrix.
However, Eq.~\eqref{spacecomm} does not have solutions for arbitrarily
sized matrices, hence the volume $\V$ has to satisfy certain properties.
In particular,
in the irreducible case, we know that all solutions of
Eq.~\eqref{spacecomm} must have a rank proportional to $N$. Thus,
$\V/N\in \mathbb{Z}$.  This expresses the {\em incompatibility} of twisted
boundary conditions with matter fields in the fundamental
representation. In practice, it simply forces the lattice in which the
fundamental fields live to have a minimal size. For the case of
four dimensions and symmetric twist the gauge fields can be thought of
as living in an effective box of lateral size $\sqrt{N}$. Hence, it
seems natural to require the matter fields to live in a similar box or
a multiple of it. This is $\V\propto N^2$,  more than what is actually needed. 
It is this construction that has been used in Refs.~\cite{\MESONS,Perez:2020vbn,Bonanno:2025hzr,\PIPI} to
compute the meson spectra in the large $N$ limit. 

For fields in the adjoint representation the $\tilde{\Gamma}_\mu$
commute and there are no restrictions on the size of the lattice.
Reducing the volume to $\V=1$ one  gets the twisted reduced model of
Ref.~\cite{\ADJOINT}. In an arbitrary volume the
$\tilde{\Gamma}_\mu$ are diagonalized by going to the standard Fourier
basis. 

For the two-index symmetric or anti-symmetric representation $\KR=2$.
For the symmetric twist with $\hL$ odd, the volume requirement is the
same as for the fundamental representation. For $\hL$ even, the
irreducible representations of the relevant twist algebra have dimension
$N/4$ and there are several inequivalent ones (see
section~\ref{sec:twoindex}).

Hence, the overall conclusion is that there is no problem in coupling
matter fields to the twisted matrix gauge fields, provided these fields 
propagate in an appropriate lattice. In particular, this space-time
must admit  a representation of the twist matrices with a twist-tensor
$-\KR n_{\mu \nu}$. To analyse the requirements,  let us review as an 
example the case of the fundamental representation.

\input{kinetic.tex}

%% file: kinetic.tex
The commutation relation has a unique equivalence class of unitary irreducible 
representations up to multiplication by a phase~\cite{Gonzalez-Arroyo:1997ugn}. Thus, 
all representations can be constructed by direct sum of this single
class.  This implies that the matrices $\tilde{\Gamma}_\mu$ can be related to 
the twist-eaters $\Gamma_\mu^*$, as follows:
\be
\tilde{\Gamma}_\mu =\Omega (\Gamma_\mu^*\otimes D_\mu) \Omega^\dagger 
\ee
where $\Omega$ is a unitary matrix which implements the change of basis 
and the $D_\mu$ are $(\V/N)\times (\V/N)$ unitary diagonal matrices. 
Let us try to make this mapping more explicit. 

Let us first analyze the dependence on time.  Let $L_0$ be the lattice period
in the time direction. 
First of all, notice that the explicit form of the phases
$\omega_\mu(n)$, Eq.~\eqref{defomega}, depends on the choice of the matrices
$\Gamma(n)$, i.e.\ of the paths $\hat\gamma(n)$. From now on we take
\be
\label{Gammanchoice}
\Gamma(n)=\Gamma_0^{n_0}\,\Gamma_1^{n_1}\cdots\Gamma_{d-1}^{n_{d-1}}
\ee
Using the commutation relations~\eqref{commrels} one then finds
\be
\label{omegaexplicit}
\omega_\mu(n)=\frac{2\pi}{N}\sum_{\nu>\mu}n_{\mu\nu}\,n_\nu
\ee
which for the symmetric twist becomes
$\omega_\mu(n)=\frac{2\pi k}{\hL}\sum_{\nu>\mu}n_\nu$. Hence,
$\omega_\mu(n)$ only depends on the coordinates $n_\nu$ with $\nu>\mu$.
In particular, the matrices $\tilde{\Gamma}_i$ ($i\ne0$) do not
depend on $n_0$. Hence the $\tilde{\Gamma}_\mu$  matrices factor into
an $L_0\times L_0$ matrix and a $\V_s\times \V_s$ matrix as follows:
 $\tilde{\Gamma}_0=\mathbf{P}_0\otimes \mathbf{S}_0$ and $\tilde{\Gamma}_i=\II\otimes \mathbf{S}_i$.
 In the previous formula, the  matrix $\mathbf{P}_0(n_0, m_0) \equiv \delta(m_0,
 n_0+1)$.   It is easy to see that the $\mathbf{S}_\mu$ also satisfy the same twisted
  product relations.
  Hence, we have reduced all the previous conditions to refer  only to the spatial
volume $\V_s$.  Furthermore, the relation with the twist-eaters now reads 
\be
\mathbf{S}_\mu =\Omega (\Gamma_\mu^*\otimes D_\mu) \Omega^\dagger
\ee
where $D_\mu$ are now $\V_s/N\times \V_s/N$ diagonal, unitary matrices. 
The explicit form of the $\Omega$ matrices depends on the value of the
twist tensor $n_{\mu \nu}$ and on the choice of twist eaters. There
are, however, some general properties of the $D_\mu$ matrices that do
not depend on this choice. To study this problem one has to consider
the group  generated by multiplication of the $\mathbf{S}_\mu$ matrices and
the centre of this group, namely those products  that commute with
all elements of the algebra. For example, we might consider an element 
given by 
\be
\mathbf{S}(v)=\mathbf{S}_0^{v_0}\, \mathbf{S}_1^{v_1} \cdots  \mathbf{S}_{d-1}^{v_{d-1}}
\ee
such that it commutes with all $\mathbf{S}_\mu$. These combinations can be
called Casimirs (Casimir operators) and for the irreducible representation 
they must be a
multiple of the identity. Indeed, one can choose unitary twist-eaters
(not necessarily of determinant equal to 1) for which all Casimirs are
equal to 1. Using this fact and the equivalence relation mentioned
earlier one can relate the Casimirs with the values of the matrices 
$D_\mu$. For example, 
\be
\mathbf{S}(v)=\Omega \left( \II\otimes(D_0^{v_0} D_1^{v_1} \cdots 
D_{d-1}^{v_{d-1}})\right) \Omega^\dagger  
\ee
Since all the Casimirs commute among themselves they can be
simultaneously diagonalized. This identifies $\Omega$ as the unitary
matrix that implements this diagonalization. Furthermore, the 
diagonal elements of the $D_\mu$ are directly connected to the
eigenvalues of all our Casimirs. Periodic boundary conditions for all our
fields require $\mathbf{S}_i^{L_i}=\II$. Hence, $\mathbf{S}_i^{L_i}$ must be
an element of the centre, and this imposes conditions on the values of
$L_i$. This periodicity condition also imposes that
$D_i^{L_i}=\II$ and hence all its diagonal elements must have the form 
$e^{i p_i}\equiv \exp\{2 \pi i m_i/L_i\}$ for some integer $m_i$. These values are
naturally interpreted as plane waves.  However, not all $\V_s$ plane waves
appear as eigenvalues.  Let us identify the different irreducible
blocks by the vector $\vec{p}$ corresponding to the phases of the simultaneous
eigenstates of all $D_i$. The set of possible values of $\vec{p}$
defines a set $\Lambda$. Necessarily the number of elements of this
set is at most $\V_s/N$. It would be equal to this number if there
were no degeneracies. In appendix~\ref{appendixA} we give explicitly the case of
symmetric twist in 2 and 4 dimensions. The latter provides an example with
degeneracies. 

\section{Kinetic terms}
\label{sec:kinetic}
In general the action corresponding to the matter fields contains 
potential terms which  typically involve all fields multiplied at the same
point in a gauge invariant way. The gauge fields do not appear in them.
In addition, there are {\em kinetic} terms which involve covariant
derivatives and in most cases of interest are quadratic in the matter
fields. In the case of fermions, for example, we have terms of the form
\be
\sum_{n m} \bar\Psi(n) \mathbf{D}(n,m) \Psi(m)
\ee
where the matrix $\mathbf{D}$ is called the  Dirac matrix or
operator (we actually include the mass term in it). On the lattice there 
are different discretized versions with
their pros and cons. Each case is referred to as a different type of
lattice fermions: Wilson, staggered, overlap, twisted mass, etc.
Indeed, within each type one can consider different versions of the
matrix $\mathbf{D}$ with various levels of {\em improvement}. All types contain
the covariant derivatives  constructed from the parallel transporters.
Hence using  $\delta^R_\mu$ and its adjoint, we can immediately couple
any matter field to the twisted matrices of the TEK model. In
particular, the Wilson-Dirac operator is a matrix acting on colour,
spinor and space-time degrees of freedom. We use the conventions of
Ref.~\cite{\PIPI}, with Wilson parameter $r=1$. After gauge
transforming to the $\chi(n)$ basis, it takes the form
\bea
\nonumber
&&\frac{1}{2\kappa}\,\II- \frac{1}{2} \sum_\mu \left((\II+\gamma_\mu)\otimes
U_\mu\otimes \tG_\mu + (\II-\gamma_\mu) \otimes U^\dagger_\mu\otimes
\tG^\dagger_\mu\right)= \\
&&\Omega \left( \frac{1}{2\kappa}\,\II- \frac{1}{2} \sum_\mu
\left((\II+\gamma_\mu)\otimes U_\mu\otimes \Gamma_\mu^* \otimes D_\mu +
(\II-\gamma_\mu) \otimes U^\dagger_\mu\otimes \Gamma_\mu^T \otimes
D_\mu^* \right) \right) \Omega^\dagger
\eea
where $\Omega$ acts on the space-time indices.

The inversion of the Dirac matrix gives rise to the propagator. This
task is greatly simplified, since the matrices $D_\mu$ are diagonal. In
each subspace $D_\mu$ is just given by $e^{i p_\mu}$, and the operator to
invert is the $4N^2\times 4N^2$ reduced Wilson-Dirac matrix
\be
\label{Dk}
\mathcal{D}(p)= \frac{1}{2\kappa}\, \II-\frac{1}{2}\sum_\mu\left(
(\II+\gamma_\mu)\otimes e^{ip_\mu}\mathcal{W}_\mu+(\II-\gamma_\mu)\otimes
e^{-ip_\mu}\mathcal{W}_\mu^\dagger\right) \ ; \quad \mathcal{W}_\mu=U_\mu\otimes
\Gamma_\mu^*
\ee
(the factor $\Gamma^T_\mu$ in the previous expression is
$\Gamma^{*\,\dagger}_\mu$). Its inverse $S(p)=\mathcal{D}^{-1}(p)$ is the
quark propagator. This reduces the computational task considerably.

The same applies to bosonic matter fields. For a complex scalar field
$\Phi$ in the representation $R$, the kinetic term is built from the
covariant lattice Laplacian
\be
\sum_n\sum_\mu\left(2\,\Phi^\dagger(n)\Phi(n)-\Phi^\dagger(n)V^R_\mu(n)
\Phi(n+\hat\mu)-\Phi^\dagger(n+\hat\mu)V^{R\,\dagger}_\mu(n)\Phi(n)\right)
\ee
After the change of variables $\Phi(n)=\Gamma^R(n)\phi(n)$ and the
decomposition of the $\tilde\Gamma^R_\mu$, the scalar propagator is
obtained by inverting $m^2+\sum_\mu\big(2-e^{ip_\mu}\mathcal{W}_\mu-
e^{-ip_\mu}\mathcal{W}^\dagger_\mu\big)$, with $\mathcal{W}_\mu$ as in
Eq.~\eqref{Dk} for the fundamental representation (for other
representations $\Gamma^*_\mu$ is replaced by the appropriate twist eaters). All the results of the following sections concerning
correlation functions apply to scalars with this replacement. In the
dynamical case, the inverse determinant of this operator replaces the
fermion determinant in the reduced weight.

%% file: observables.tex
\section{Fermionic observables}
\label{sec:observables}

Reduction implies a limitation on the class of observables that can be
computed with the reduced model. These have to be those that, after
integrating out the fermions, are given by a single trace in colour
space. Nevertheless, this class contains many interesting physical
quantities. It has already been exploited to obtain the meson
masses~\cite{\MESONS,Perez:2020vbn,Bonanno:2025hzr}, the pion decay
constant and the chiral condensate~\cite{Bonanno:2025hzr}, and the $I=2$
pion scattering length~\cite{\PIPI}, and the quark momentum fraction
of the pion~\cite{Zhu:2026zvb}, in the standard 't~Hooft large $N$
limit ($N_f/N \longrightarrow 0$). In the present section we will see
that one can enlarge the set of computable observables to include other
interesting quantities such as dispersion relations, form factors,
couplings among mesons and resonance widths.

The physical observables involving matter fields are expectation values
of products of gauge invariant operators. In the case of fermions, the
simplest ones are local bilinears of the form
\be
\label{bilinear}
O_A(n)=\bar\Psi(n)\,\gamma_A\,\Psi(n)
\ee
where $\gamma_A$ acts on spinor (and possibly flavour) indices.
Non-local bilinears, in which $\bar\Psi$ and $\Psi$ are connected by a
product of gauge links, can be treated in the same way. After
integrating out the fermion fields, the expectation value of a product
of bilinears becomes a sum of products of traces of quark propagators
along closed quark loops. At large $N$ the leading contribution to the
connected correlation function of flavour non-singlet bilinears comes
from a single quark loop. Let us begin by recalling the case of the
two-point function, which allowed the computation of meson
masses~\cite{\MESONS}.

\subsection{The two-point function and meson masses}
\label{sec:obs_twopoint}

Let us restrict ourselves for simplicity to the case of Wilson fermions
in the fundamental representation and symmetric twist. The same
construction applies to other cases. Let the valence quarks live in a
periodic box of size $L_\mu=l_\mu\hL$, with $l_\mu$ positive integers,
and volume $\V=\prod_\mu L_\mu$. We will consider the following
observable:
\be
\langle O_A(0)\, O_B(n) \rangle = -\big\langle \TR \big(\gamma_A\,
\mathcal{S}(0,n)\, \gamma_B\, \mathcal{S}(n,0)\big)
\big\rangle_{\mathrm{TEK}}
\ee
where $\mathcal{S}(n,m)$ is the quark propagator in the box, in the
background of the gauge field $V_\mu(n)$ of the TEK model, and the trace
runs over colour, flavour and spin indices. We consider first the case
of zero spatial momentum. Since the gauge field is invariant under
translations up to a gauge transformation, the correlator only depends
on the separation of the two operators. Hence, we can average over the
position of the second operator, keeping the separation between the two
operators fixed. Writing the constraint on the time separation as a Fourier sum
in the time direction one gets
\bea
\nonumber
C_{AB}(n_0)&\equiv&\sum_{\vec{n}} \langle O_A(0)\, O_B(n_0,\vec{n})
\rangle = \frac{1}{\V}\sum_{m,\,n'}\delta_{n'_0-m_0,\,n_0}\,
\langle O_A(m)\, O_B(n')\rangle\\
\label{twopointzero}
&=& -\frac{1}{L_0\,\V}\sum_{q_0} e^{-i q_0 n_0}\big\langle \TR'
\big(\gamma_A\, \hat{\mathcal{S}}(q_0)\, \gamma_B\,
\hat{\mathcal{S}}(0)\big) \big\rangle_{\mathrm{TEK}}
\eea
where $q_0\in\frac{2\pi}{L_0}\mathbb{Z}$. The factor $1/\V$, with $\V$
the four-dimensional volume of the box, comes from this average,
and the factor $1/L_0$ from the Fourier representation of the
Kronecker delta in time. The trace $\TR'$
includes the sum over all space-time points. The propagator
$\hat{\mathcal{S}}(q_0)$ is obtained by conjugating $\mathcal{S}$ with
the diagonal matrix $e^{i q_0 n_0}$. This amounts to the replacement
$V_0(n) \longrightarrow e^{i q_0} V_0(n)$ in the Dirac matrix, or
equivalently $U_0 \longrightarrow e^{i q_0} U_0$. Because of the trace
over space-time, one can now rotate the propagators using $\Omega$ to
the basis in which the covariant derivative adopts a simple form in
terms of the complex conjugate of the twist eaters
(section~\ref{sec:kinetic}). The trace splits into a sum over the
$\V/N$ blocks labelled by the eigenvalues $e^{ip_\mu}$ of $\mathbf{P}_0$
and $D_\mu$. In each block the propagator is $S(p)=\mathcal{D}^{-1}(p)$,
the inverse of the reduced Wilson-Dirac operator of Eq.~\eqref{Dk}.
The components of $p$ which are multiples of $2\pi/\hL$ can be absorbed
into the twist eaters (see Eq.~\eqref{absorb} below and
appendix~\ref{appendixA}). The remaining part of the Bloch momenta takes
values in the set $\mathcal{B}$ of momenta of the form
$k_\mu=\frac{2\pi}{L_\mu}j_\mu$, with $0\le j_\mu<l_\mu$. It contains
$|\mathcal{B}|=\prod_\mu l_\mu$ elements, each one appearing in
$\V/(N|\mathcal{B}|)$ blocks. Notice that the restriction to $\mathcal{B}$ is
a matter of convenience. One could equally sum over all the Bloch momenta
$p_\mu=\frac{2\pi}{L_\mu}m_\mu$, with $0\le m_\mu<L_\mu$. Since the additional
ones differ from those of $\mathcal{B}$ by multiples of $2\pi/\hL$, which
can be absorbed by a rotation of the twist eaters, this only changes the
normalization. Altogether, one gets
\be
\label{mesoncorr}
C_{AB}(n_0)=-\frac{1}{L_0}\sum_{q_0} e^{-i q_0 n_0}\,
\frac{1}{N|\mathcal{B}|}\sum_{k\in\mathcal{B}} \big\langle \TR\big(
\gamma_A\, S(k+q)\, \gamma_B\, S(k)\big)\big\rangle_{\mathrm{TEK}}
\ee
with $q=(q_0,\vec{0})$, and where now the trace runs over spinor, colour and twist-eater indices.
Notice that the time momentum $q_0$ enters only one of the two
propagators. For $l_\mu=1$ the set $\mathcal{B}$ only contains $k=0$, and
Eq.~\eqref{mesoncorr} is the formula for meson correlators of
Ref.~\cite{\MESONS}. Already for $l_0=1$ it gives the correlators at all
time separations $n_0=0,\ldots,\hL-1$. Larger values of $l_0$ give a
longer time extent, such as the value $l_0=2$ used in Ref.~\cite{\PIPI}. In
expectation values, if the full $\mathbb{Z}_N^4$ centre symmetry is not
spontaneously broken, the terms of the average over $\mathcal{B}$ with
$e^{ik_\mu}\in\mathbb{Z}_N$ coincide with the term $k=0$. Indeed, the
phase can be absorbed by the change of variables $U_\mu\rightarrow
e^{ik_\mu}U_\mu$, which leaves the TEK measure invariant. This is not
the case at very weak coupling, where only the
$\mathbb{Z}_{\hL}^4$ subgroup survives. Meson masses
follow from the exponential decay of $C_{AB}(n_0)$ at large $n_0$.

In practice, it is useful to complement the local bilinears with
spatially smeared operators, as done in
Refs.~\cite{\BALIMESONS,Perez:2020vbn,Bonanno:2025hzr}, with possibly
smeared gauge links~\cite{Albanese:1987ds}. These operators are extended in space but
have the same quantum numbers, and they are non-local bilinears of the
type mentioned above. In the reduced model the smearing operator
is built, as the Dirac operator, out of the matrices $e^{ip_\mu}\mathcal{W}_\mu$.
All correlators between operators with the same quantum numbers share
the same spectrum. Hence, a matrix of correlators among several smeared
operators can be analysed with the generalized eigenvalue problem
(GEVP)~\cite{Michael:1985ne,Luscher:1990ck,Blossier:2009kd}. This
improves the overlap with the ground state, gives access to excited
states, and has been an important ingredient in the determination of
meson masses with the reduced
model~\cite{\MESONS,Perez:2020vbn,Bonanno:2025hzr,Bonanno:2026nty}.

\subsection{The general formula}
\label{sec:obs_general}

Now consider $s$ bilinears carrying non-zero momenta
\be
\label{bilinearp}
\hat O_{A_j}(p^{(j)})=\sum_n e^{-i p^{(j)}\cdot n}\, O_{A_j}(n)\ ,\qquad
j=1,\ldots,s
\ee
with $p^{(j)}_\mu\in\frac{2\pi}{L_\mu}\mathbb{Z}$. By translation
invariance, the expectation value of their product vanishes unless
$\sum_j p^{(j)}=0$, and we can write
\be
\label{Gdef}
\big\langle \hat O_{A_1}(p^{(1)})\cdots \hat O_{A_s}(p^{(s)})\big\rangle=
\V\,\delta_{\sum_j p^{(j)},0}\ G_{A_1\ldots A_s}(p^{(1)},\ldots,p^{(s)})
\ee
The function $G$ is the correlation function Fourier transformed in all
positions but one. Let us define the partial sums
$P^{(j)}=p^{(1)}+\cdots+p^{(j)}$, so that $P^{(s)}=0$. The single quark
loop contribution to $G$ is obtained exactly as in the previous
subsection. The phase $e^{-ip^{(j)}\cdot n}$ at the $j$-th vertex can be
written as the product of the diagonal matrices $e^{iP^{(j-1)}\cdot n}$
and $e^{-iP^{(j)}\cdot n}$. By the cyclicity of the trace, each propagator
$\mathcal{S}$ going from the $j$-th to the $(j+1)$-th vertex appears
conjugated by $e^{iP^{(j)}\cdot n}$, which amounts to the replacement
$U_\mu\rightarrow e^{iP^{(j)}_\mu}U_\mu$. After rotating with $\Omega$ to
the block basis as before, one gets
\bea
\nonumber
&&G_{A_1\ldots A_s}(p^{(1)},\ldots,p^{(s)})=\\
\label{npoint}
&&\qquad -\frac{1}{N\,|\mathcal{B}|}
\sum_{k\in \mathcal{B}} \Big\langle\TR\Big(\gamma_{A_1}\, S(k+P^{(1)})\,
\gamma_{A_2}\, S(k+P^{(2)})\cdots \gamma_{A_s}\, S(k+P^{(s)})\Big)
\Big\rangle_{\mathrm{TEK}}
\eea
The trace runs over spinor, flavour, colour and twist-eater indices. For $s=2$
this reproduces Eq.~\eqref{mesoncorr}.

Eq.~\eqref{npoint} is the contribution of a quark loop going through the
vertices in the order $1\rightarrow 2\rightarrow\cdots\rightarrow
s\rightarrow 1$. The trace is invariant under cyclic permutations, but for
$s>2$ the loop can also visit the vertices in other orders. The complete
single loop contribution is obtained by summing Eq.~\eqref{npoint} over
the $(s-1)!$ orderings of the operators which are not related by cyclic
permutations, with the partial sums $P^{(j)}$ computed for each
ordering. The flavour structure of the bilinears, included in the
matrices $\gamma_{A_j}$, may select some of these orderings. For
example, for the three-point function of a meson made of a $u$ quark and
a $\bar d$ antiquark with a flavour diagonal current (section~\ref{sec:obs_ff}),
there are two orderings, which correspond to the insertion of the
current on the $u$ and on the $\bar d$ quark lines. The Wick contractions
also give products of traces, corresponding to several quark loops. In
the reduced model the gauge field is invariant under translations, up to
a gauge transformation, for every configuration. Hence, each trace is
separately invariant under translations and vanishes unless the momenta
of the bilinears inserted in it add up to zero. Therefore, these
contributions are absent if no proper subset of the momenta adds up to
zero.

For completeness, an alternative derivation based on the hopping parameter
expansion is given in appendix~\ref{app:observables}. Although not needed
to establish Eq.~\eqref{npoint}, it illustrates how the formula works: the factor
$\TR(\Gamma^*(\gamma))$ forces the quark loop to close modulo $\hL$, and
the average over $k\in\mathcal{B}$ forces it to close modulo $L_\mu$.
The resulting sum over closed loops is term by term identical to the one
obtained with quarks propagating in the box of size $L_\mu$.

Masses, energies and matrix elements are extracted from the dependence
of the correlators on Euclidean time. As in Eq.~\eqref{mesoncorr}, the
time dependence is recovered by a discrete Fourier transform in the
temporal components $p^{(j)}_0\in\frac{2\pi}{L_0}\mathbb{Z}$ of the
momenta. Placing the first operator at $t_1=0$,
\be
\label{timecorr}
G(t_2,\ldots,t_s;\vec p^{\,(1)},\ldots,\vec p^{\,(s)})=\frac{1}{L_0^{\,s-1}}
\sum_{p^{(2)}_0,\ldots,p^{(s)}_0} \exp\Big\{i\sum_{j=2}^s
p^{(j)}_0\,t_j\Big\}\, G(p^{(1)},\ldots,p^{(s)})
\ee
with $p^{(1)}_0=-\sum_{j\ge 2}p^{(j)}_0$. For the two-point function, for
instance,
\be
\label{twopointtime}
C(t;\vec p)=-\frac{1}{L_0}\sum_{p_0}e^{-ip_0t}\,\frac{1}{N|\mathcal{B}|}
\sum_{k\in\mathcal{B}}\Big\langle\TR\Big(\gamma_{A_1}S(k+p)\,\gamma_{A_2}\,
S(k)\Big)\Big\rangle_{\mathrm{TEK}}, \qquad p=(p_0,\vec p)
\ee
which generalizes Eq.~\eqref{mesoncorr} to non-zero spatial momentum.
For two- and four-point functions at vanishing spatial momenta,
Eq.~\eqref{timecorr} reduces to the expressions used in
Refs.~\cite{\MESONS,\PIPI}. We will also use operators Fourier transformed only in space,
\be
\hat O(t,\vec p)=\sum_{\vec n}e^{-i\vec p\cdot\vec n}\,O(t,\vec n)
\ee
In the
following we denote by
$C_2(t;\vec p)=\langle \hat O_M(t,\vec p)\,O_M^\dagger(0)\rangle$ the
two-point function of a meson interpolating operator $O_M$ with momentum
$\vec p$. For large $t$ it behaves as
\be
\label{C2asympt}
C_2(t;\vec p)\simeq\frac{|Z_M(\vec p)|^2}{2E_M(\vec p)}\, e^{-E_M(\vec p)\,t}
\ee
where $Z_M(\vec p)=\langle 0|O_M(0)|M(\vec p)\rangle$, and we use the
relativistic normalization of states,
\be
\langle M(\vec p)|M(\vec p\,')\rangle=2E_M(\vec p)\,V_s\,\delta_{\vec
p,\vec p\,'}
\ee
with $V_s$ the spatial volume.

\subsection{Momentum as a colour insertion}
\label{sec:obs_colour}

The formula simplifies further when the momenta are integer multiples of
$2\pi/\hL$. The reason is a simple property of the twist eaters. For any
$P_\mu\in\frac{2\pi}{\hL}\mathbb{Z}$ there exists a unitary matrix
$\Omega_P$ such that
\be
\label{absorb}
e^{i P_\mu}\, \Gamma_\mu^* = \Omega_P\, \Gamma_\mu^*\, \Omega_P^\dagger
\quad \forall \mu
\ee
The matrix $\Omega_P$ is a product of powers of the twist eaters
themselves (see appendix~\ref{app:dynamical} for the explicit
construction). Hence, the phases can be absorbed into the twist eaters,
and $S(k+P)=\Omega_P\,S(k)\,\Omega_P^\dagger$, where $\Omega_P$ acts on
the twist-eater index. Inserting this in Eq.~\eqref{npoint}, the
correlation function becomes
\bea
\nonumber
G_{A_1\ldots A_s}&=&-\frac{1}{N\,|\mathcal{B}|}\sum_{k\in
\mathcal{B}}\Big\langle\TR\Big(\big(\gamma_{A_1}\otimes\widehat\Omega_1\big)\,
S(k)\, \big(\gamma_{A_2}\otimes\widehat\Omega_2\big)\, S(k)\cdots
\big(\gamma_{A_s}\otimes\widehat\Omega_s\big)\,
S(k)\Big)\Big\rangle_{\mathrm{TEK}} \\
\label{npointcolour}
\widehat\Omega_j&=&\Omega^\dagger_{P^{(j-1)}}\Omega_{P^{(j)}}
\eea
with $P^{(0)}=0$. Each $\widehat\Omega_j$ is, up to a phase, the product
of twist eaters associated with the momentum $p^{(j)}$ injected at the
$j$-th vertex. In other words, in the reduced model spatial momentum is
transferred to the quark loop through the colour (twist-eater) degrees
of freedom. This is the fermionic counterpart of the well-known
correspondence between colour and space-time momenta in the TEK
model~\cite{\TEKTWO}. In practice, only the propagator $S(k)$ at the
momenta of $\mathcal{B}$ is needed. Momenta which are multiples of
$2\pi/\hL$ enter only through the insertion of fixed sparse matrices.
In particular, for $l_\mu=1$ the set $\mathcal{B}$ only contains $k=0$,
and all momenta $p\in\frac{2\pi}{\hL}\mathbb{Z}^4$, including their
temporal components, are obtained from the single propagator $S(0)$.
Notice that the momenta cannot be removed from the correlation function
by a rotation inside the trace. For $s=2$, Eq.~\eqref{npoint} reads
$\TR(\gamma_{A_1}S(k+p)\gamma_{A_2}S(k))$: the momentum enters only one
of the two propagators. A rotation by $\Omega_P$ changes both
propagators, but leaves the difference of their momenta unchanged.

\subsection{Arbitrary momenta}
\label{sec:obs_arbitrary}

Momenta which are not multiples of $2\pi/\hL$ can be reached by
choosing $l_\mu>1$ for the valence quarks, or even by letting them
propagate on the infinite lattice. In the latter case the sum over
$\mathcal{B}$ becomes an integral over the cell $[0,2\pi/\hL)^4$ and
any momentum is allowed. Computing this integral for each configuration
is very costly. A practical alternative, which gives the same result on
average, is to assign a random Bloch momentum $k$ in the cell to each
gauge configuration. The danger of this procedure is that a single
random phase per configuration breaks some of the symmetries, such as
those relating $k$ and $-k$ or the different directions. This can be
avoided by using several values of $k$, related by these symmetries, on
the same configuration. This procedure was used in Ref.~\cite{\MESONS},
and in most cases it has worked well in practice. The gauge fields are not affected, and their
finite $N$ corrections remain those of a box of size $\hL$. This is
analogous to the use of partially twisted boundary conditions for
valence quarks in ordinary lattice
simulations~\cite{Bedaque:2004kc,deDivitiis:2004kq, Sachrajda:2004mi}.
In the quenched case (and to leading order in $1/N$) no sea quarks are
present, so there is no partial quenching inconsistency. In our case,
momenta can be tuned continuously at no additional cost in the gauge
sector. This is an important advantage for the determination of form
factors as functions of the momentum transfer.

\subsection{Form factors}
\label{sec:obs_ff}

Consider the three-point function
\be
C_3(t_f,t;\vec p_f,\vec p_i)=\big\langle \hat O_M(t_f,\vec p_f)\,
\hat J(t,-\vec q)\, O_M^\dagger(0)\big\rangle
\ee
where $J$ is a fermion bilinear (for instance, a component of the
vector current) and $\vec q=\vec p_f-\vec p_i$ is the momentum
transfer. The source $O_M^\dagger(0)$ then creates a meson with momentum
$\vec p_i$. At $N=\infty$ the quark-disconnected contributions are
suppressed. The three-point function is then given by
Eqs.~\eqref{npoint} and~\eqref{timecorr} with $s=3$, summed over the
two orderings of the operators allowed by their flavour
content. For $0\ll t\ll t_f$ the overlap
factors and the exponentials cancel in the standard ratio
\be
\label{ratioFF}
R(t_f,t)=\frac{C_3(t_f,t;\vec p_f,\vec p_i)}{C_2(t_f;\vec p_f)}
\left[\frac{C_2(t_f-t;\vec p_i)\,C_2(t;\vec p_f)\,C_2(t_f;\vec p_f)}
{C_2(t_f-t;\vec p_f)\,C_2(t;\vec p_i)\,C_2(t_f;\vec p_i)}\right]^{1/2}
\longrightarrow\ \frac{\langle M(\vec p_f)|J|M(\vec p_i)\rangle}
{2\sqrt{E_M(\vec p_f)E_M(\vec p_i)}}
\ee
For the pion and the vector current $V_\mu$ one has
$\langle\pi(\vec p_f)|V_\mu|\pi(\vec p_i)\rangle=Z_V^{-1}(p_f+p_i)_\mu\,
F_\pi(q^2)$, with $Z_V$ the renormalization constant of the lattice
current. At leading order in $1/N$ multi-meson cuts are absent, and
the only singularities of $F_\pi$ as a function of $q^2$ are the poles
associated with the vector mesons~\cite{Witten:1979kh}. Since the
momenta of the valence quarks can be tuned continuously
(section~\ref{sec:obs_arbitrary}), $F_\pi$ can be mapped as a function
of the momentum transfer. The
same method applies to other matrix elements, such as transition form
factors or the matrix elements of the axial current.
Forward matrix elements of twist-two operators, which give the moments
of parton distributions, have recently been computed with the TEK model
using the Feynman-Hellmann method~\cite{Zhu:2026zvb}.

\subsection{Couplings and widths of resonances}
\label{sec:obs_widths}

At large $N$ mesons are stable. The amplitude for the decay of a meson
into two mesons is of order $1/\sqrt{N}$, and the widths are of order
$1/N$~\cite{\LARGEN,Witten:1979kh}. Consider, for example, the
$\rho\rightarrow\pi\pi$ decay, and let $g_{\rho\pi\pi}$ be the
corresponding coupling. The quantity $\sqrt{N}g_{\rho\pi\pi}$ has a
finite limit, determined by planar diagrams with a single quark loop and
three meson insertions. It can be computed in the reduced model as
follows. In a finite box, the $\rho$ at rest and the two-pion
state $|\pi(\vec p)\pi(-\vec p)\rangle$ are eigenstates of the
Hamiltonian at $N=\infty$. At the next order in $1/N$ they mix through a
transition amplitude $x$ of order $1/\sqrt{N}$. Consider the correlator
between a $\rho$ interpolating operator at rest and the two-pion operator
$O_{\pi\pi}(t)=\hat O_\pi(t,\vec p)\,\hat O_\pi(t,-\vec p)$,
projected onto the quantum numbers of the $\rho$. To first order in $x$,
and with states normalized to one, the overlaps cancel in the ratio
\be
\label{rhopipi}
\frac{C_{\pi\pi,\rho}(t)}{\sqrt{C_{\rho\rho}(t)\,C_{\pi\pi,\pi\pi}(t)}}\
\simeq\ x\, \frac{\sinh(\Delta t/2)}{\Delta/2}\ ,\qquad
\Delta=E_{\pi\pi}-E_\rho
\ee
which reduces to $x\,t$ for $E_{\pi\pi}=E_\rho$~\cite{McNeile:2002fh}.
Here $C_{\pi\pi,\rho}(t)=\langle O_{\pi\pi}(t)\,
O_\rho^\dagger(0)\rangle$ is a three-point function of bilinears, two
of them at equal times, and its leading contribution is a single quark
loop given by Eq.~\eqref{npoint}. The diagonal correlators
$C_{\rho\rho}$ and $C_{\pi\pi,\pi\pi}$ also give the energies. The
latter is, at leading order, the product of two pion two-point
functions. The transition amplitude $x$ is related to
$g_{\rho\pi\pi}$ by a known kinematical factor, which accounts for the
normalization of states in the finite
box~\cite{McNeile:2002fh,Lellouch:2000pv}. Finally, the width follows
from $\Gamma_\rho=g^2_{\rho\pi\pi}\,|\vec p_\pi|^3/(6\pi m_\rho^2)$, where $|\vec p_\pi|$ is
the momentum of the pions in the rest frame of the $\rho$. This method
has been used in ordinary lattice QCD~\cite{McNeile:2002fh}, where it
relies on treating the transition to first order. At large $N$ this
treatment becomes exact at leading order in $1/N$. Moreover, the freedom
to tune the momenta of the valence quarks allows one to bring
$E_{\pi\pi}$ close to $m_\rho$, where the extraction is cleanest.
Alternatively, the coupling can be obtained from the $1/N$ shift of the
energy levels with the finite volume formalism for unstable
particles~\cite{Luscher:1990ux,Luscher:1991cf}, as done for $\pi\pi$
scattering in Ref.~\cite{\PIPI}.

\subsection{Other applications}
\label{sec:obs_applications}

Two-point functions at non-zero spatial momentum give the dispersion
relations $E(\vec p)$ of the mesons. Their comparison with the continuum
dispersion relation is a direct test of the restoration of rotational
symmetry and of the absence of finite $N$ effects related to the
reduction. Four-point functions with non-zero total momentum extend the
computation of scattering lengths of Ref.~\cite{\PIPI} to phase shifts
at several energies. To our knowledge, none of these quantities has been
computed directly at $N=\infty$.

All these observables can also be computed with dynamical fermions,
using the configurations of the model of section~\ref{sec:dynamical}.
In the Veneziano limit, however, the number of open decay channels grows
with $N_f$, and the widths are no longer suppressed.

%% file: dynamical.tex
\section{Dynamical fermions}
\label{sec:dynamical}

In the previous sections fermions were treated as probes: the gauge
configurations are generated with the pure gauge TEK action and the quark
propagators are computed in that background. This is the correct
procedure in the 't Hooft limit, in which the number of flavours $N_f$
stays fixed as $N\to\infty$ and quark loops are suppressed. The situation
changes in the Veneziano limit~\cite{Veneziano:1976wm}, in which $N\to
\infty$ with
\be
\label{xf}
x_f\equiv \frac{N_f}{N}
\ee
held fixed. Quark loops now contribute at leading order and the fermion
determinant has to be included in the probability distribution. This
limit is interesting for many reasons. For example, the first two
coefficients of the $\beta$ function are universal. The first one changes
sign at $x_f=11/2$, where asymptotic freedom is lost. Slightly below this
value the second coefficient has the opposite sign, and perturbation theory
predicts an infrared fixed point~\cite{Caswell:1974gg,Banks:1981nn}. This
suggests the existence of a range of values of $x_f$, the conformal window,
in which the theory is conformal in the infrared. Its extent, and in
particular the location of its lower end, cannot be established reliably
with perturbative methods and has been the subject of many studies. We will
not take sides on this issue. Our point is that the technique presented
here allows these questions to be studied directly in the large $N$
limit. To our knowledge, the Veneziano limit has never been studied on the lattice
directly at $N=\infty$. In this section we show that the formalism
developed in the previous sections leads to a very simple reduced model
for this limit.

To simplify the presentation we will focus on fermions in the
fundamental representation, Wilson discretization and symmetric twist
$N=\hL^2$, $n_{\mu\nu}=k\hL$ for $\nu>\mu$. We fix the twist eaters
to satisfy $\Gamma_\mu^{\hL}=\II$. Other choices are discussed at the end
of the section. Our conventions for the Wilson-Dirac operator acting on
fields living in a lattice are
\be
\label{WilsonDirac}
D_{n m}= \frac{1}{2\kappa}\,\delta_{n m}-\frac{1}{2}\sum_\mu\left(
(\II+\gamma_\mu)\, V_\mu(n)\,\delta_{m,n+\hat\mu}+(\II-\gamma_\mu)\,
V_\mu^\dagger(m)\,\delta_{m, n-\hat\mu}\right)
\ee
where $\kappa$ is the hopping parameter and the Wilson parameter is set to $r=1$.
The operator is diagonal in flavour, so that $N_f$ degenerate flavours
contribute with a factor $(\det D)^{N_f}$.

\subsection{The reduced fermionic weight}
\label{sec:dyn_weight}

Our main result is that the reduced model with $N_f$ dynamical flavours
is given by the following partition function
\be
\label{Zdyn}
Z=\prod_\mu\left(\int dU_\mu\right)\ e^{-S_{\mathrm{TEK}}[U]}\
\Big(\det \mathcal{D}(U)\Big)^{N_f/N}
\ee
where $\mathcal{D}(U)\equiv\mathcal{D}(p=0)$ is the $4N^2\times 4N^2$
reduced Wilson-Dirac operator of Eq.~\eqref{Dk}. It is the same operator
that enters the computation of meson masses and of the observables of
section~\ref{sec:observables} in the quenched case. The weight in Eq.~\eqref{Zdyn} can be justified in two
different ways, which we now describe. The first one keeps the
fermions in a box of size $\hL^4$ and uses the Bloch-type decomposition
of the previous sections. The second one reduces the fermions all the way
to a single point by adding a twist in flavour space. Remarkably, both
give the same answer.

\paragraph{Fermions in a box of size $\hL^4$.}
As explained in section~\ref{sec:matter}, the gauge field
$V_\mu(n)=\Gamma(n)U_\mu\Gamma_\mu^\dagger\Gamma^\dagger(n)$ is defined
on the infinite lattice. Since $\Gamma_\mu^{\hL}$ is an element of the
centre, it is periodic with period $\hL$ in all directions. Hence, we
can let the fermions live in a periodic box of size $\hL^4$ and volume
$\V=N^2$. The Wilson action of the gauge field in this box is simply $\V
S_{\mathrm{TEK}}[U]$. In other words, the TEK action is the action per
unit cell. It is natural to define the reduced model including fermions
in the same way, namely by taking the $\V$-th root of the full weight of
the box:
\be
\label{perunitcell}
\left(e^{-\V S_{\mathrm{TEK}}[U]} \left(\det D_{\mathrm{box}}\right)^{N_f}
\right)^{1/\V}
\ee
To compute $\det D_{\mathrm{box}}$, we perform the change of variables
$\Psi(n)=\Gamma(n)\chi(n)$ and the decomposition
$\tilde\Gamma_\mu=\Omega(\Gamma_\mu^*\otimes D_\mu)\Omega^\dagger$
explained in the previous sections. The Wilson-Dirac operator in the
box breaks into $\V/N=N$ blocks. Each block is labelled by the
eigenvalues $e^{i p_\mu}$ of the diagonal matrices $D_\mu$, and has
the form $\mathcal{D}(U)$ with $\mathcal{W}_\mu$ replaced by $e^{i
p_\mu}\mathcal{W}_\mu$. For the box of size $\hL^4$ the phases are
$\hL$-th roots of unity, $p_\mu\in \frac{2\pi}{\hL}\mathbb{Z}$. Now
the key observation is that, by Eq.~\eqref{absorb}, these phases can be
absorbed by a change of basis that only acts on the twist eaters. Thus,
all the blocks have the same determinant, and
\be
\label{detbox}
\det D_{\mathrm{box}}=\Big(\det \mathcal{D}(U)\Big)^{N}
\ee
holds exactly for every configuration $U_\mu$. Inserting this into
Eq.~\eqref{perunitcell} gives Eq.~\eqref{Zdyn}. In appendix~\ref{app:dynamical}
we also verify this identity by comparing the hopping parameter
expansions of both sides. The quark loops of the reduced model,
weighted by $\TR(U(\gamma))\TR(\Gamma^*(\gamma))$, reproduce one by one
the quark loops winding around the $\hL^4$ box. Paths that do not close
modulo $\hL$ drop out because $\TR(\Gamma^*(\gamma))=0$.

\paragraph{Colour-flavour twist.}
There is another way to arrive at the same model, which is closer to
the spirit of the TEK model. In the pure gauge case the reduction to a
single point is possible because the gauge field is blind to the
centre, so that one can impose twisted boundary conditions with period
one. Fermions in the fundamental representation are not centre-blind,
but the obstruction can be removed by twisting also in flavour space,
as suggested long ago by Cohen and G\'omez~\cite{Cohen:1983sd}.
This idea was used shortly afterwards by Das~\cite{Das:1983pm} to
propose a twisted reduced model with quarks,
which reproduces the leading term of the Veneziano expansion.
Let $N_f=mN$, with $m$ a positive integer, and let the flavour index of
the fermion field be split as $(i,s)$ with $i=1,\ldots ,N$ and
$s=1,\ldots ,m$. For each value of $s$, the field $\Psi^a_{i}(n)$ can be
seen as an $N\times N$ matrix which transforms as the
$(\mathbf{N},\bar{\mathbf{N}})$ representation of $SU(N)_{\mathrm{c}}\times
SU(N)_{\mathrm{f}}$. In this representation the diagonal subgroup of
the centre $\mathbb{Z}_N\times\mathbb{Z}_N$ acts trivially, just as for
the adjoint. Hence, we can impose the same twisted boundary conditions
that apply to the gauge field
\be
\label{cftwist}
\Psi(n+\hat\mu)=\Gamma_\mu\,\Psi(n)\,\Gamma_\mu^\dagger
\quad \Longrightarrow \quad \Psi(n)=\Gamma(n)\,\Psi(0)\,\Gamma^\dagger(n)
\ee
The matrix acting from the right is a flavour transformation. This is
the same as coupling the fermions to a flavour gauge field which takes
the trivial value $V^{\mathrm{f}}_\mu(n)=\II$, and twisting both
groups simultaneously. In terms of the reduced variables of the TEK
model, the flavour links are not dynamical and are given by the twist
eaters themselves. Inserting Eq.~\eqref{cftwist} in the Wilson action, the
contribution of every lattice point is the same and equal to
$\TR(\bar\Psi\,\mathcal{D}\Psi)$, with $\Psi\equiv\Psi(0)$ and
\be
\label{Dmatrix}
\mathcal{D}\Psi= \frac{1}{2\kappa}\Psi-\frac{1}{2}\sum_\mu\left(
(\II+\gamma_\mu)\, U_\mu\,\Psi\,\Gamma_\mu^\dagger+(\II-\gamma_\mu)\,
U_\mu^\dagger\,\Psi\,\Gamma_\mu\right)
\ee
This is just $\mathcal{D}(0)$ of Eq.~\eqref{Dk} written in matrix form. Integrating over
the $m$ copies of the fermion field gives $(\det\mathcal{D})^m=(\det
\mathcal{D})^{N_f/N}$, in agreement with Eq.~\eqref{Zdyn}. Notice the
analogy with the twisted reduced model of adjoint
fermions~\cite{\ADJOINT}, where the operator acts as $U_\mu\Psi
U_\mu^\dagger$. In the present case the link acting from the right is
frozen to its classical value $\Gamma_\mu$. As a consequence, the
computational cost of simulating Eq.~\eqref{Zdyn} with Hybrid Monte Carlo
is of the same order as in the adjoint case, which has been successfully
simulated at large values of $N$~\cite{\ADJOINT,\SUSYTEK}. The
$N_f=N$ case is the simplest one. In general, the colour-flavour twist
makes sense of the Veneziano limit at integer values of $x_f$. The range
$m\le 5$ covers the whole region of asymptotic freedom, including the
conformal window.

\subsection{Symmetries}
\label{sec:dyn_sym}

The operator $\mathcal{D}$ satisfies $\gamma_5\mathcal{D}\gamma_5=
\mathcal{D}^\dagger$. Hence, its determinant is real. For even $m$ the
weight is positive, while for odd $m$ one faces the same potential sign
problem as with an odd number of Wilson flavours at light quark masses.

The TEK action is invariant under the $\mathbb{Z}_N^4$ centre
transformations $U_\mu\rightarrow z_\mu U_\mu$. Dynamical fundamental
fermions are expected to break this symmetry explicitly, but the
breaking is only partial. Eq.~\eqref{absorb} shows that the determinant of
$\mathcal{D}$ is exactly invariant under the subgroup $\mathbb{Z}_{\hL}^4$
($z_\mu^{\hL}=1$). This is precisely the subgroup that guarantees the
vanishing of the expectation value of $\TR(U(\gamma))$ for all paths
$\gamma$ which are not closed modulo $\hL$. The remaining transformations
multiply the Polyakov loops of the $\hL^4$ box by a phase. Their breaking
by the fermions is the usual one for periodic quarks in a finite box,
and its effects vanish as the size of the box, $\hL=\sqrt{N}$, goes to
infinity. On the other hand, an exact symmetry of the weight can still be
broken spontaneously. In perturbation theory, gluon loops induce an
attraction among the eigenvalues of the Polyakov loops. As a consequence,
the dominant configurations have Polyakov loops close to elements of the
centre, which breaks the centre
symmetry~\cite{Gonzalez-Arroyo:1983osz}. This is the reason why the naive
Eguchi-Kawai reduction fails, and what motivated the quenched
Eguchi-Kawai model~\cite{\QEK}. Loops of massless adjoint fermions with
periodic boundary conditions produce the opposite effect, a repulsion among
the eigenvalues, which can restore the symmetry for a sufficiently large
number of flavours~\cite{\VOLINDTHREE}. For massive fermions the
cancellation is only partial. Even for two flavours of adjoint fermions,
the use of twisted boundary conditions turns out to be
useful~\cite{\ADJOINT}. In our case the role of the twist is the same as in
the pure gauge model. The fundamental quarks do not break the
$\mathbb{Z}_{\hL}^4$ symmetry explicitly, but whether they help or hinder
its realization is a dynamical question. As in the pure gauge case, it has
to be monitored in the simulations.

Concerning flavour symmetry, the two derivations of Eq.~\eqref{Zdyn}
look different. In the box picture all $N_f$ flavours are periodic and
the $SU(N_f)$ flavour symmetry is intact. In the colour-flavour
twisted picture it is broken by the boundary conditions down to the
subgroup commuting with the twist eaters, $U(m)$. Since both pictures
lead to the same gauge field distribution, this difference only
affects the choice of valence quark observables. For flavour
non-singlet mesons the correlators are given by the same formulas as in
the quenched case, now evaluated on the configurations generated
with Eq.~\eqref{Zdyn}. Flavour singlet channels receive additional
contributions from disconnected diagrams, which are of order $x_f$ and
therefore not suppressed in the Veneziano limit. They can be computed
with stochastic estimators of the fermion traces.

\subsection{Validity of the reduction}
\label{sec:dyn_validity}

It is important to state clearly what has been proven and what is
assumed. The identity~\eqref{detbox} is exact. Hence, the reduced model
Eq.~\eqref{Zdyn} is equivalent to the lattice gauge theory with $N_f$
periodic quarks on a box of size $\hL^4$, restricted to gauge field
configurations which are invariant under translations up to a twist. The
assumption that, in the large $N$ limit, this restriction does not
modify the expectation values of Wilson loops and fermionic observables
is the same that underlies the TEK model itself. It can be supported by
the same type of arguments as in the pure gauge case: loop equations,
in which quark loops now enter at leading order, and perturbation theory.
None of them is a rigorous proof. In this respect, the situation for
fundamental fermions is better than for adjoint fermions. In the latter
case the reduction of the fermions to a single point is an additional
assumption~\cite{\ADJOINT}, while for fundamental fermions the reduced
model already incorporates fermions propagating in a box of size
$\hL^4$, without further approximation. Finite $N$ corrections are then of
the same nature as in the quenched case: finite volume effects for a
box of size $\sqrt{N}$, plus non-planar corrections. Inside the
conformal window, where there is no mass gap, the dependence on $N$
should then be governed by finite-size scaling in $\hL=\sqrt{N}$.

\subsection{Other options and extensions}
\label{sec:dyn_ext}

The construction admits several variations, which we only list here.
Some technical details are collected in appendix~\ref{app:dynamical}.
\begin{itemize}
\item {\em Non-integer $x_f$.} The box derivation is valid for any
value of $N_f$. Hence, Eq.~\eqref{Zdyn} can be simulated for any real
$x_f$ using the Rational Hybrid Monte Carlo
algorithm~\cite{Clark:2006fx}. Only the colour-flavour twisted
interpretation requires $x_f$ to be an integer. Notice also that keeping
$N_f$ fixed as $N\to \infty$ produces a weight $(\det\mathcal{D})^{N_f/N}$
whose effect is suppressed by $1/N$, consistently with the quenched
limit. Since the reduction is only valid at leading order in $1/N$, this
does not give access to $1/N$ corrections.
\item {\em Other boxes and twists.} If fermions are placed in a box of
size $l_0\hL\times(l\hL)^3$, the Bloch phases are not all absorbable.
In that case one obtains the geometric mean of $\det\mathcal{D}$ over
the inequivalent Bloch momenta, which should agree with
Eq.~\eqref{Zdyn} at large $N$. Twist tensors other than the symmetric one,
or with $\gcd(k,\hL)\ne 1$, lead to twist algebras with smaller
irreducible representations. These allow colour-flavour twists with
$N_f$ a multiple of a smaller number, at the price of preserving a
smaller subgroup of the centre symmetry.
\item {\em Other discretizations.} The reduction only requires replacing
the parallel transporters $V_\mu(n)$ by $\mathcal{W}_\mu$. Hence, it
applies to any lattice Dirac operator built out of them. This includes
improved Wilson fermions, and also the overlap operator with a Wilson
kernel. Twisted mass fermions~\cite{Frezzotti:2000nk,Frezzotti:2003ni} are particularly
natural, since the twisted mass term is itself a flavour
matrix and can be combined with the colour-flavour twist.
\item {\em Other representations.} For a representation $R$ of
$N$-ality $\KR$, the matrices $\Gamma^*_\mu$ in $\mathcal{W}_\mu$ are
replaced by an irreducible solution of the twist algebra with twist
tensor $-\KR n_{\mu\nu}$, of dimension $\mathcal{N}_R$. The weight
becomes $(\det\mathcal{D}_R)^{N_f/\mathcal{N}_R}$. For the adjoint
representation $\mathcal{N}_R=1$, and one recovers the model of
Ref.~\cite{\ADJOINT}. The two-index symmetric and antisymmetric
representations are discussed in section~\ref{sec:twoindex}. They are of
interest in connection with orientifold planar
equivalence~\cite{Armoni:2003gp}.
\end{itemize}

%% file: twoindex.tex
\section{Two-index representations and orientifold planar equivalence}
\label{sec:twoindex}

The construction of the previous sections applies to any representation of
the gauge group. Here we work out the case of fermions in the two-index
symmetric (S) and antisymmetric (A) representations. These representations
are interesting for at least two reasons. First, their quark loops are of
the same order as gluon loops, just as for adjoint fermions. Hence, they
are dynamical in the large $N$ limit even for a fixed number of flavours.
Second, they are related to $\mathcal{N}=1$ supersymmetric Yang-Mills theory
by orientifold planar equivalence~\cite{Armoni:2003gp,Armoni:2003fb,
Armoni:2004uu}. Furthermore, the antisymmetric representation provides an
alternative large $N$ extrapolation of QCD. For $SU(3)$ it coincides with
the antifundamental, $\bar{\mathbf{3}}$, so that QCD can be seen as the
$N=3$ member of a family of theories with quarks in the two-index
antisymmetric representation. This is the large $N$ limit proposed by
Corrigan and Ramond~\cite{Corrigan:1979xf}, which, unlike the 't~Hooft
limit, keeps quark loops at leading order.

\subsection{The reduced model}
\label{sec:twoindex_red}

A fermion field in the two-index representations can be written as an
$N\times N$ matrix $\Psi_{ab}=\pm\Psi_{ba}$ (with spinor and flavour
indices omitted). It transforms as $\Psi\rightarrow g\Psi g^T$. The
parallel transporter acts as $\Psi\rightarrow V_\mu\Psi V_\mu^T$. The
$N$-ality of these representations is $\KR=2$. Following
section~\ref{sec:matter}, we change variables to
$\Psi(n)=\Gamma(n)\chi(n)\Gamma^T(n)$. In the new variables the transporter
becomes
\be
\chi\rightarrow e^{2i\omega_\mu(n)}\, U_\mu\,\chi\, U_\mu^T
\ee
so that the space-time matrices $\tilde\Gamma_\mu$ have phases
$e^{2i\omega_\mu(n)}$. They satisfy the twist algebra with twist tensor
$-2n_{\mu\nu}$. For the symmetric twist with $\hL$ odd, $2k$ is coprime with
$\hL$. The irreducible representation of this algebra is then
$N$-dimensional and unique up to equivalence and phases. It is given by
the complex conjugate of a set of twist eaters $\Gamma^{(2)}_\mu$ for the
symmetric twist with $k$ replaced by $2k$. All the steps of
sections~\ref{sec:observables} and~\ref{sec:dynamical} go through with the
replacement
\be
\label{W2}
\mathcal{W}_\mu=U_\mu\otimes\Gamma^*_\mu\ \longrightarrow\
\mathcal{W}^{(R)}_\mu=U^R_\mu\otimes\Gamma^{(2)\,*}_\mu
\ee
where $U^R_\mu$ is the TEK link in the S or A representation. The
operator $\mathcal{W}^{(R)}_\mu$ acts on tensors $\Psi_{ab,i}$, symmetric or
antisymmetric in $ab$, as
\be
\Psi_{ab,i}\ \rightarrow\ (U_\mu)_{aa'}(U_\mu)_{bb'}\,(\Gamma_\mu^{(2)\,*})_{ii'}\,
\Psi_{a'b',i'}
\ee
In particular:
\begin{itemize}
\item The Bloch phases in a box of size $\hL^4$ are again absorbed by
products of the $\Gamma^{(2)\,*}_\mu$, since $2k$ is invertible modulo
$\hL$. Hence, the fermion determinant in the box is exactly
$(\det\mathcal{D}_R)^N$, and the reduced model with $N_f$ dynamical
flavours has the weight
\be
\label{Zdyn2}
e^{-S_{\mathrm{TEK}}[U]}\ \Big(\det\mathcal{D}_R(U)\Big)^{N_f/N}
\ee
where $\mathcal{D}_R$ is the reduced Wilson-Dirac operator built with
$\mathcal{W}^{(R)}_\mu$. Its dimension is $4\times\frac{N(N\pm1)}{2}\times
N$, so that $\log\det\mathcal{D}_R$ is of order $N^3$. The exponent
$N_f/N$ then gives a contribution of order $N_f N^2$, the same as the gauge
action, as expected for two-index fermions.
\item Correlation functions of bilinears are given by Eq.~\eqref{npoint},
with $\mathcal{W}_\mu$ replaced by $\mathcal{W}^{(R)}_\mu$ and the
normalization factor $1/N$ replaced by the inverse dimension of the
irreducible representation of the twist algebra (here also $1/N$).
\end{itemize}

There are two important differences with the fundamental case. First,
for two-index fermions the natural limit is $N_f$ fixed. The exponent
$N_f/N$ in Eq.~\eqref{Zdyn2} is then smaller than one, so it cannot be
interpreted with a colour-flavour twist. It can, however, be simulated with
the Rational Hybrid Monte Carlo algorithm~\cite{Clark:2006fx}. Notice that
this fractional power does not raise the locality issues that arise with
rooted staggered fermions. It is the exact $N$-th root of a determinant
whose $N$ factors are identical, see Eq.~\eqref{detbox}. Second, the
computational cost is higher. The operator $\mathcal{W}^{(R)}_\mu$ acts with
a dense $SU(N)$ matrix on two colour indices, so that each application
costs $O(N^4)$ operations, compared to $O(N^3)$ for fundamental and adjoint
fermions.

For $\hL$ even, $\gcd(2k,\hL)=2$. The irreducible representations of the
twist algebra with twist $-2n_{\mu\nu}$ then have dimension $(\hL/2)^2=N/4$.
Moreover, there are several inequivalent ones, distinguished by the values
of the Casimir operators $\tilde\Gamma_\mu^{\hL/2}$. In that case the blocks
of the Wilson-Dirac operator in the box are no longer all equivalent. The
reduced weight is then the geometric mean of the determinants of the
inequivalent blocks. This is also related to the fact that, for even $N$,
the $\mathbb{Z}_2$ subgroup of the centre acts trivially on two-index
fields. For simplicity we recommend taking $\hL$ odd.

\subsection{Orientifold planar equivalence}
\label{sec:orientifold}

Orientifold planar equivalence states that, at $N=\infty$, the theory with
$N_f$ Dirac fermions in the two-index antisymmetric (or symmetric)
representation is equivalent to the theory with $N_f$ Majorana fermions in
the adjoint representation, in their common bosonic, charge-conjugation
even, sector~\cite{Armoni:2003gp,Armoni:2003fb,Armoni:2004uu}. For $N_f=1$
the adjoint theory is $\mathcal{N}=1$ supersymmetric Yang-Mills theory, and
the equivalence predicts, for example, the quark condensate of
one-flavour QCD (which, at $N=3$, coincides with the antisymmetric
theory). The equivalence has been established in perturbation theory and
argued to hold non-perturbatively, provided charge conjugation is not
spontaneously broken~\cite{Unsal:2006pj}. Aspects of its lattice
formulation are discussed in Ref.~\cite{Patella:2005vx}.

The reduced models of this paper allow a direct non-perturbative test of
the equivalence at $N=\infty$, along the lines proposed by Armoni, Shifman
and Veneziano~\cite{Armoni:2003gp,Armoni:2004uu}. The adjoint side is the twisted reduced
model of $\mathcal{N}=1$ supersymmetric Yang-Mills theory, which has
already been simulated~\cite{\SUSYTEK}. The two-index side is the model
Eq.~\eqref{Zdyn2} with $N_f=1$. Both share the same gauge action and the
same twist. They differ only in the fermionic weight. Observables in
the common sector, such as Wilson loops, the string tension or the gluino
and quark condensates, can be computed in both models and compared. Charge
conjugation acts on the TEK variables as $U_\mu\rightarrow U_\mu^*$. This
maps the twist $n_{\mu\nu}$ into $-n_{\mu\nu}$, so in the reduced model it
has to be combined with a relabelling of the directions. The absence of its
spontaneous breaking can be monitored directly in the simulations.

%% file: neq4.tex
\section{Extended supersymmetry: $\mathcal{N}=4$ super Yang-Mills}
\label{sec:neq4}

$\mathcal{N}=4$ supersymmetric Yang-Mills theory is a very special theory,
being finite and conformal. It lies at the centre of the holographic
correspondence with string theory, in which the limit of infinite number of
colours plays a distinguished role. Thus, investigating its
non-perturbative properties at large $N$ seems very important. The main
obstacle for a lattice formulation is the conflict between discretization
and supersymmetry. A way out was found by Kaplan and \"Unsal~\cite{Kaplan:2005ta}, and
developed by Catterall, Kaplan and \"Unsal~\cite{Catterall:2009it}. Using a twisted
formulation of the supersymmetry algebra, they constructed a lattice
model on the $A_4^*$ lattice which preserves one exact supercharge. This is
enough to ensure that the full theory is recovered in the continuum limit
after tuning, at most, a single marginal
coupling~\cite{Catterall:2009it}. The model has been studied numerically
over the last
years~\cite{Joseph:2011xy,Catterall:2014vga,Catterall:2015ira,Catterall:2020lsi},
but always for a small number of colours, given the computational
difficulty of handling a large number of degrees of freedom. Other matrix
model approaches to the planar theory have also been
proposed~\cite{Ishii:2008ib,Ishiki:2008te}.

All the fields of $\mathcal{N}=4$ super Yang-Mills theory transform in the
adjoint representation. Hence, a priori, there is no obstacle to applying
twisted volume reduction, just as for adjoint QCD and $\mathcal{N}=1$
supersymmetric Yang-Mills theory~\cite{\ADJOINT,\SUSYTEK}. The new features
are that the lattice is not hypercubic, that it has five link directions,
and that the links are complexified. In this section we consider the
reduction preserving the exact lattice supersymmetry. This was first done
by \"Unsal~\cite{Unsal:2005us} (see Ref.~\cite{Unsal:2004cf} for a
two-dimensional precursor), who reduced the hypercubic version of the
lattice model of Ref.~\cite{Kaplan:2005ta} to a single point with twisted
boundary conditions, obtaining a supersymmetric deformation of the IIB
matrix model (see also Ref.~\cite{Unsal:2008kx} for the $A_4^*$ case). It
is amusing that the lattice model of Ref.~\cite{Kaplan:2005ta} was itself
obtained by orbifolding a supersymmetric matrix model, so that twisted
reduction leads back to a (deformed) matrix model. The interpretation is,
however, different. In Refs.~\cite{Unsal:2005us,Unsal:2008kx} the reduced
model was used as a finite-volume matrix regularization of the theory, with
the size of the matrices, $\hL^2k$, providing the $\hL^4$ points of a
non-commutative lattice for a $U(k)$ theory. Here, as for the TEK model,
the size of the matrices is the number of colours, and the reduced model
describes the planar lattice theory in infinite volume at fixed 't~Hooft
coupling. The continuum limit is then that of the planar lattice
theory~\cite{Catterall:2009it}.

\subsection{The lattice model}
We follow the conventions of Ref.~\cite{Catterall:2020lsi}. The $A_4^*$
lattice is generated by five vectors $e_a$, $a=1,\ldots,5$, which satisfy
$\sum_a e_a=0$. They can be chosen as the weights of the fundamental
representation of $SU(5)$:
\begin{align}
e_1&=\Big(\tfrac{1}{\sqrt{2}},\tfrac{1}{\sqrt{6}},\tfrac{1}{\sqrt{12}},\tfrac{1}{\sqrt{20}}\Big),&
e_2&=\Big(-\tfrac{1}{\sqrt{2}},\tfrac{1}{\sqrt{6}},\tfrac{1}{\sqrt{12}},\tfrac{1}{\sqrt{20}}\Big),&
e_3&=\Big(0,-\tfrac{2}{\sqrt{6}},\tfrac{1}{\sqrt{12}},\tfrac{1}{\sqrt{20}}\Big),\nonumber\\
e_4&=\Big(0,0,-\tfrac{3}{\sqrt{12}},\tfrac{1}{\sqrt{20}}\Big),&
e_5&=\Big(0,0,0,-\tfrac{4}{\sqrt{20}}\Big).&&
\end{align}
This is a very symmetric choice: all vectors have the same length,
$e_a\cdot e_a=4/5$, and $e_a\cdot e_b=-1/5$ for $a\ne b$. The bosonic fields
are five complex $N\times N$ matrices $V_a(n)$, living on the links joining
$n$ and $n+e_a$. They pack together the four gauge fields and the six
scalars of the continuum theory. The fermions are site fields $\eta(n)$,
link fields $\psi_a(n)$, and fields $\chi_{ab}(n)=-\chi_{ba}(n)$ which
live on the links joining $n+e_a+e_b$ with $n$. All fields take values in
the algebra of $U(N)$, extended to complex matrices. The exact supercharge
$\mathcal{Q}$ acts as
\be
\mathcal{Q}V_a=\psi_a,\quad \mathcal{Q}\psi_a=0,\quad
\mathcal{Q}\chi_{ab}=\bar{F}_{ab},\quad \mathcal{Q}\eta=d,\quad
\mathcal{Q}d=0,\quad \mathcal{Q}\bar{V}_a=0
\ee
where $\bar V_a=V_a^\dagger$, $d$ is an auxiliary field and the lattice
field strength is
\be
\label{Fab}
F_{ab}(n)=V_a(n)V_b(n+e_a)-V_b(n)V_a(n+e_b)
\ee
After integrating out $d$, the action is $S=S_b+S_f+S_{\mathrm{closed}}$,
with
\begin{align}
\label{SbN4}
S_b&=\frac{N}{4\lambda}\sum_n\Big[\Tr\big(\bar{F}_{ab}F_{ab}\big)+\frac12
\Tr\big(\bar{\mathcal{D}}_aV_a\big)^2\Big]\\
\label{SfN4}
S_f&=-\frac{N}{4\lambda}\sum_n\Tr\Big[\chi_{ab}\,\mathcal{D}_{[a}\psi_{b]}+
\eta\,\bar{\mathcal{D}}_a\psi_a\Big]\\
\label{SclosedN4}
S_{\mathrm{closed}}&=-\frac{N}{16\lambda}\sum_n\epsilon_{abcde}\,\Tr\Big[\chi_{ab}\,
\bar{\mathcal{D}}_c\chi_{de}\Big]
\end{align}
where $\lambda$ is the 't~Hooft coupling and repeated indices are summed.
The lattice covariant differences are
\begin{align}
\bar{\mathcal{D}}_aV_a(n)&=V_a(n)\bar{V}_a(n)-\bar{V}_a(n-e_a)V_a(n-e_a)\nonumber\\
\mathcal{D}_a\psi_b(n)&=V_a(n)\psi_b(n+e_a)-\psi_b(n)V_a(n+e_b)\nonumber\\
\bar{\mathcal{D}}_a\psi_a(n)&=\psi_a(n)\bar{V}_a(n)-\bar{V}_a(n-e_a)\psi_a(n-e_a)\\
\bar{\mathcal{D}}_c\chi_{de}(n)&=\bar{V}_c(n-e_c)\chi_{de}(n+e_a+e_b)-
\chi_{de}(n-e_d-e_e)\bar{V}_c(n+e_a+e_b)\nonumber
\end{align}
The term $S_b+S_f$ is $\mathcal{Q}$-exact, and $S_{\mathrm{closed}}$ is
$\mathcal{Q}$-closed by virtue of an exact lattice Bianchi identity. In
practice, two additional terms are added. A soft supersymmetry-breaking mass
term
\be
\label{muterm}
S_{\mathrm{mass}}=\mu^2\sum_n\Tr\big(\bar{V}_a(n)V_a(n)-\II\big)^2
\ee
lifts the flat directions and forces the links to fluctuate around unitary
matrices, which allows the expansion around the identity needed for the
continuum limit~\cite{Catterall:2009it,Catterall:2015ira}. The flat
directions of the bosonic action are one of the main difficulties of the
lattice formulation. As we will see below, twisted reduction frustrates
most of them. Furthermore, in
Ref.~\cite{Catterall:2020lsi} a $\mathcal{Q}$-exact term was added which
drives $\det V_a(n)$ to one, breaking the $U(N)$ gauge symmetry down to
$SU(N)$. This eliminates a lattice artifact phase at strong coupling.

\subsection{Twisted reduction on the $A_4^*$ lattice}
As in section~\ref{sec:tek}, we consider fields which are periodic modulo
gauge transformations by twist matrices. Since all fields are in the
adjoint representation, this amounts to
\be
\label{N4periodic}
f(n+e_a)=\Gamma_a\, f(n)\,\Gamma_a^\dagger
\ee
for all fields $f$. Paths going from $n$ to $n+e_a+e_b$ along different
links give products of twist matrices which differ by a phase, which is
irrelevant in Eq.~\eqref{N4periodic}. The new feature is the relation
$\sum_a e_a=0$. Consistency of Eq.~\eqref{N4periodic} then demands that
$\Gamma_1\Gamma_2\Gamma_3\Gamma_4\Gamma_5$ be proportional to the identity.
Given four matrices $\Gamma_\mu$, $\mu=1,\ldots,4$, this fixes $\Gamma_5$ up
to a phase. We will take $\Gamma_5=(\Gamma_1\Gamma_2\Gamma_3\Gamma_4)^{-1}$.
The twist matrices satisfy
\be
\Gamma_a\Gamma_b=z_{ab}\,\Gamma_b\Gamma_a,\qquad z_{ab}=e^{2\pi i
n_{ab}/N}
\ee
where now the twist tensor $n_{ab}$ is a $5\times5$ antisymmetric matrix.
The condition on $\Gamma_5$ implies
\be
\label{rowsum}
\sum_{b=1}^5 n_{ab}=0\ \ (\mathrm{mod}\ N)
\ee
so $n_{ab}$ is determined by its $4\times4$ block $n_{\mu\nu}$, which is an
ordinary four-dimensional twist tensor.

Following the TEK construction, the reduced model variables are
\be
\label{N4variables}
U_a=V_a(0)\,\Gamma_a,\qquad \hat\psi_a=\psi_a(0)\,\Gamma_a,\qquad
\hat\chi_{ab}=\Gamma_b^\dagger\Gamma_a^\dagger\,\chi_{ab}(0),\qquad
\hat\eta=\eta(0)
\ee
They transform as $X\rightarrow\Omega X\Omega^\dagger$ under the remaining
gauge symmetry. Notice that the $U_a$ are now complex matrices. Replacing
the fields in the lattice action, all space-time dependence disappears and
the action per lattice point becomes (see appendix~\ref{app:neq4} for the
derivation)
\begin{align}
\label{SbN4red}
S_b&=\frac{N}{4\lambda}\Big[\sum_{a,b}\Tr\big(\hat{F}_{ab}\hat{F}_{ab}^\dagger\big)+\frac12
\Tr\Big(\sum_a[U_a,U_a^\dagger]\Big)^2\Big],\qquad
\hat{F}_{ab}=U_aU_b-z_{ab}\,U_bU_a \\
\label{SfN4red}
S_f&=-\frac{N}{4\lambda}\Tr\Big[\hat\chi_{ab}\Big(U_a\hat\psi_b+\hat\psi_aU_b-z_{ab}
\big(U_b\hat\psi_a+\hat\psi_bU_a\big)\Big)+\hat\eta\,\big(\hat\psi_aU_a^\dagger-U_a^\dagger\hat\psi_a\big)\Big]
\end{align}
The term $\Tr(\hat{F}_{ab}\hat{F}_{ab}^\dagger)$ is
\be
\Tr\Big(U_aU_bU_b^\dagger U_a^\dagger+U_bU_aU_a^\dagger U_b^\dagger-z_{ab}^*\,
U_aU_bU_a^\dagger U_b^\dagger-z_{ab}\,U_bU_aU_b^\dagger U_a^\dagger\Big)
\ee
For unitary $U_a$ it reduces to $2N-2\,\mathrm{Re}\big(z_{ab}^*\Tr(U_aU_bU_a^\dagger
U_b^\dagger)\big)$, which is the TEK action. The closed term becomes
\be
\label{SclosedN4red}
S_{\mathrm{closed}}=-\frac{N}{16\lambda}\,\epsilon_{abcde}\,
\Tr\Big[\hat\chi_{ab}\Big(\phi^{(1)}_{abcde}\,U_c^\dagger\hat\chi_{de}-
\phi^{(2)}_{abcde}\,\hat\chi_{de}U_c^\dagger\Big)\Big]
\ee
where the phases are defined by
$\Gamma_c\Gamma_a\Gamma_b\Gamma_d\Gamma_e=\phi^{(1)}_{abcde}\,\II$ and
$\Gamma_d\Gamma_e\Gamma_a\Gamma_b\Gamma_c=\phi^{(2)}_{abcde}\,\II$. They are
products of the $z_{ab}$. The mass term becomes
$\mu^2\Tr(U_a^\dagger U_a-\II)^2$. The twist eaters can be chosen in
$SU(N)$, so that $\det V_a(0)=\det U_a$ and the determinant term of
Ref.~\cite{Catterall:2020lsi} is also reduced trivially.

The reduction preserves the exact supersymmetry. Indeed,
Eq.~\eqref{N4periodic} defines a subspace of field space which is mapped
into itself by $\mathcal{Q}$. In the reduced variables
\be
\mathcal{Q}U_a=\hat\psi_a,\qquad \mathcal{Q}\hat\chi_{ab}=\hat{F}_{ab}^\dagger,
\qquad \mathcal{Q}\hat\eta=d,\qquad \mathcal{Q}U^\dagger_a=0
\ee
and the reduced action is $\mathcal{Q}$-invariant. At finite $N$ the
reduced model can be viewed as a supersymmetric lattice theory on a
non-commutative torus. Supersymmetric lattice formulations of
non-commutative gauge theories were studied in Ref.~\cite{Nishimura:2003tf}. The model also has a
$\mathbb{Z}_N^4$ centre symmetry, $U_a\rightarrow z_aU_a$,
$\hat\psi_a\rightarrow z_a\hat\psi_a$, $\hat\chi_{ab}\rightarrow
z_a^*z_b^*\hat\chi_{ab}$, with $z_a\in\mathbb{Z}_N$ and $\prod_az_a=1$. As
in the TEK model, volume independence requires that a large enough
subgroup of it is not spontaneously broken. This is what the
twist ensures at weak coupling.

\subsection{Choice of twist}
\label{sec:N4twist}
To preserve as much as possible of the symmetry of the $A_4^*$ lattice, we
take
\be
\label{N4twist}
n_{ab}=k\hL\, s_{ab},\qquad
s=\begin{pmatrix} 0 & 1 & -1 & 1 & -1 \\ -1 & 0 & 1 & -1 & 1 \\
1& -1 & 0 & 1 & -1 \\ -1 & 1 & -1 & 0 & 1 \\ 1 & -1 & 1 & -1 & 0 \end{pmatrix}
\ee
with $N=\hL^2$ and $k$ coprime with $\hL$. The integer $k$ is kept free.
This is useful, since appropriate choices have been found to considerably
reduce the size of non-planar contributions in various
theories~\cite{Perez:2017jyq,Bribian:2019ybc,Chamizo:2016msz}, including
those involving adjoint fermions~\cite{\ADJOINT}. The matrix $s$ is invariant under
cyclic permutations of the five directions and its rows add up to zero, as
required by Eq.~\eqref{rowsum}. Its $4\times4$ block has unit Pfaffian, so
that the four-dimensional twist $n_{\mu\nu}$ is orthogonal and equivalent to
the symmetric twist with the same $k$. Hence, the twist eaters $\Gamma_\mu$,
$\mu=1,\ldots,4$, are irreducible and unique up to similarity and phases.
They generate the algebra of all $N\times N$ complex matrices.

The bosonic action vanishes if and only if $\hat{F}_{ab}=0$ for all
$a,b$ and $\sum_a[U_a,U_a^\dagger]=0$. The mass term requires, in
addition, that the $U_a$ are unitary. Hence, the minima of the action are
\be
U_a=c_a\,\Omega\,\Gamma_a\,\Omega^\dagger,\qquad |c_a|=1
\ee
and the twist eaters are again the classical vacua of the
model. It is interesting to analyse what happens in the absence of the
mass term. On the lattice with periodic boundary conditions, the bosonic
action vanishes for constant commuting complex link matrices, which can
be simultaneously brought to diagonal form. These are the flat directions
that make the mass term necessary. In the twisted reduced model, instead,
the condition $\hat F_{ab}=0$ implies that the $U_a$ satisfy the twisted
commutation relations. If $U_1,\ldots,U_4$ are invertible, they generate
an irreducible representation of the twist algebra, and hence
$U_a=c_a\,\Omega\,\Gamma_a\,\Omega^{-1}$, with $c_a$ complex numbers and
$\Omega\in GL(N,\mathbb{C})$. The condition $\sum_a[U_a,U_a^\dagger]=0$
fixes $\Omega$ to be unitary, up to the irrelevant normalization. Thus,
the $SU(N)$ flat directions are frustrated by the twist, just as the
zero-momentum modes are absent in twisted perturbation theory. Only the
overall complex factors $c_a$, associated to the $U(1)$ part of the links,
remain flat. Hence, in the reduced model it is enough to control the
modulus of these factors, for example with a term of the form
$\mu^2\sum_a(\frac{1}{N}\Tr(U_a^\dagger U_a)-1)^2$, which only acts on the
$U(1)$ part. Notice, however, that the argument does not apply to
configurations in which some of the $U_a$ are singular, far from the
unitary ones, where other flat directions exist. Whether a mass term is
needed in practice is a question for the simulations. Conjugation by products of twist eaters multiplies $\Gamma_a$ by
elements of $\mathbb{Z}_{\hL}$. Hence, as for the symmetric twist, the
vacuum preserves a $\mathbb{Z}_{\hL}^4$ subgroup of the centre symmetry.

The space of $N\times N$ matrices has a basis $\hat\Gamma(q)$ of
eigenvectors of the adjoint action of the twist eaters:
\be
\Gamma_a\,\hat\Gamma(q)\,\Gamma_a^\dagger=e^{iq\cdot e_a}\,\hat\Gamma(q)
\ee
The momenta are of the form $q=\frac{2\pi}{\hL}\sum_am_ae_a$, with
$m_a$ integers modulo $\hL$ satisfying $\sum_am_a=0$. Then
$q\cdot e_a=2\pi m_a/\hL$, and there are $\hL^4=N^2$ of them. These are the
momenta of an $A_4^*$ lattice of $\hL$ points in each of the four
independent directions, with periodic boundary conditions. This is the
effective box of the reduced model, of the same size as for the TEK model.
The $\hat\Gamma(q)$ are defined up to a phase. The product
\be
\hat\Gamma(p)\,\hat\Gamma(q)=e^{i\alpha(p,q)}\,\hat\Gamma(p+q)
\ee
contains the phases which characterize the twisted perturbation theory of
the model. Redefining the phases of the basis changes
$\alpha(p,q)\rightarrow\alpha(p,q)+\alpha(p)+\alpha(q)-\alpha(p+q)$. As in
the TEK model, the phases that cannot be removed are the source of the
finite $N$ corrections~\cite{\TEKTWO,Perez:2017jyq}.

The numerical simulation of the reduced model has a cost similar to that
of the twisted reduced model of $\mathcal{N}=1$ super Yang-Mills
theory~\cite{\SUSYTEK}. All operations are $N\times N$ matrix
multiplications, of cost $O(N^3)$. The Pfaffian of the fermion matrix, of
dimension $16N^2$, can be handled with the Rational Hybrid Monte Carlo
algorithm~\cite{Clark:2006fx}, as on the lattice~\cite{Catterall:2020lsi}.
Its phase has to be monitored, as in lattice studies.

%% file: conclusions.tex
\section{Conclusions}
\label{sec:conclusions}

In this paper we have shown how to couple matter fields in arbitrary
representations of the gauge group to the twisted Eguchi-Kawai model. The
key idea is to keep the matter fields on an extended or infinite lattice,
while the gauge field is determined by the TEK matrices $U_\mu$ through its
periodicity modulo twist matrices. After a change of variables, the
matter fields propagate in the background of the constant matrices
$U_\mu$ and of a set of space-time matrices $\tilde\Gamma_\mu$, which
satisfy the twist algebra with twist tensor $-\KR n_{\mu\nu}$. The
decomposition of these matrices into irreducible representations leads
to a Bloch-type description, in which the propagation of the matter fields
is labelled by momenta in a cell whose size depends on the $N$-ality of
the representation.

Our first result is a general formula for correlation functions of any
number of fermion bilinears carrying arbitrary momenta. When the momenta
are multiples of $2\pi/\sqrt{N}$, they are transferred to the quark loop
through insertions of twist-eater matrices. This is the fermionic version
of the correspondence between colour and space-time momenta that is at the
heart of the TEK model. Finer momenta are obtained, at no cost in the
gauge sector, by enlarging the box of the valence quarks, in analogy with
partially twisted boundary conditions. This opens the possibility of
computing, directly at $N=\infty$, a large class of observables which had
not been accessible so far: dispersion relations, form factors, couplings
among mesons and the leading $1/N$ coefficients of resonance widths. All
of them are given by planar diagrams with a single quark loop, so the
reduced model reproduces them under the same assumptions that
underlie the TEK model itself. This extends
the recent determination of $\pi\pi$ scattering lengths~\cite{\PIPI}.

Our second result is a reduced model for large $N$ QCD in the Veneziano
limit, with $x_f=N_f/N$ fixed. The fermionic weight is
$(\det\mathcal{D})^{N_f/N}$, where $\mathcal{D}$ is the same
$4N^2\times4N^2$ Wilson-Dirac operator used in the quenched case. This
weight is exactly the one of quarks propagating periodically in a box of
size $(\sqrt{N})^4$. For $N_f=mN$ it also follows from a combined
colour-flavour twist, which allows reducing the fermions to a single point
just like the gauge field. The computational cost of simulating this model
is similar to that of the adjoint and $\mathcal{N}=1$ supersymmetric
reduced models, which have already been simulated
successfully~\cite{\ADJOINT,\SUSYTEK}. The family of theories obtained by
varying $m=1,\ldots,5$ covers the whole range of asymptotic freedom,
including the conformal window. This makes it possible to compare, within
a single framework and directly at $N=\infty$, theories with very
different infrared behaviour.

The same methodology applies to other representations. For two-index
symmetric and antisymmetric fermions the reduced model has the same
structure, with a higher computational cost. Together with the twisted
reduced model of $\mathcal{N}=1$ supersymmetric Yang-Mills theory, it
allows a direct non-perturbative test of orientifold planar equivalence at
$N=\infty$.

Finally, by applying the same reduction principle to the formulation of
$\mathcal{N}=4$ super Yang-Mills theory on the $A_4^*$
lattice~\cite{Kaplan:2005ta,Catterall:2009it}, we arrive at a model of five
complex matrices and their superpartners. The model coincides, up to
conventions, with the one presented in
Refs.~\cite{Unsal:2005us,Unsal:2008kx} with a different goal in mind. The relation $\sum_ae_a=0$ among the lattice vectors
translates into a constraint on the twist tensor, which can be satisfied
with a twist invariant under cyclic permutations of the five directions.
The reduction preserves the exact lattice supersymmetry. The reduced model
offers a way to study this theory non-perturbatively at $N=\infty$, which
is the regime relevant for the holographic correspondence.

This paper provides a framework to explore various observables in many
different gauge theories in the large $N$ limit using the concept of twisted
reduction. There is, of course, a huge effort to be made in implementing
these ideas with computational resources, in order to obtain
non-perturbative determinations of the various observables, especially in
theories with dynamical fermions. In our opinion this effort is worthwhile,
and a collaboration of theoreticians and phenomenologists, together with
lattice gauge theory experts, would be welcome to determine the most
important aspects to explore.

Before closing, we want to mention that there are a number of extensions
of what has been presented here which are worth considering, and we do not
want to miss the opportunity of doing so. Let us list some of them:
\begin{enumerate}
\item Using different discretizations, both of the gauge action and of the
fermion and boson kinetic terms. Most of the previous work has dealt with
the Wilson version of the gauge action and of the Dirac operator.
Nonetheless, the framework itself allows the adoption of any other
choice of discretization. This allows, for example, Symanzik
improved~\cite{Symanzik:1983dc,Luscher:1984xn} choices that might have
smaller discretization errors. For the case of fermions, chirally invariant
choices of the Dirac operator like domain-wall~\cite{Kaplan:1992bt,
Shamir:1993zy} or overlap~\cite{Neuberger:1997fp,Neuberger:1998wv} fermions
are also interesting, and some results are already
available~\cite{Bonanno:2025bla,Bonanno:2026nty}.
\item Another possibility which is still to be explored is that of partial
reduction. A priori, there is no need to reduce the gauge fields to a single
point. The reduction can be done to a small, but larger, lattice. This adds
degrees of freedom to the gauge fields, but presumably one can reduce the
value of $N$ to compensate and still keep the finite $N$ corrections small.
In this case, there is no need to scale up the size of the lattice to
preserve centre symmetry, unlike in the construction of Narayanan and
Neuberger~\cite{\NARNEUREDCONT}. The extension is straightforward,
and the additional freedom can help, for example, to open up other values of
$N_f/N$ in the Veneziano limit.
\item A new avenue opens up if we consider, in addition, asymmetric
couplings. This is easy to implement with minor changes, and allows
exploring interesting physical properties of the theory. The idea was
advocated long ago by Das and Kogut~\cite{Das:1984xs} as a way to study the
confinement-deconfinement phase transition with the one-point model. In
practice, one can tune the couplings so as to have different lattice
spacings $a_\mu$ in each direction. In this way, sticking to the symmetric
twist, one can have different effective sizes $a_\mu\sqrt{N}$ in each
direction. Thus, one might take the continuum limit keeping some directions
finite in physical units. To signal phase transitions it is important to
realize that the Polyakov loop is now $U_\mu^{\sqrt{N}}$. This quantity is
not protected by the remaining centre symmetry of the TEK model, and its
expectation value in the temporal direction can be used to distinguish the
confinement and deconfinement regimes. This is in essence the proposal of
Das and Kogut, but the philosophy applies in many other contexts. For
example, one can study different geometries like $T^2\times\mathbb{R}^2$, $T^3\times\mathbb{R}$ or $T^4$.
Indeed, we obtained signs of a phase transition when taking all directions
equal in size and growing from small to large~\cite{Bribian:2015msc}. This
would be a large $N$ phase transition, and it does not spoil the subgroup
of centre symmetry necessary to ensure the validity of reduction.
The use of asymmetric couplings seems to us also a more efficient way to
achieve the goals pursued in Ref.~\cite{Hamada:2025whg}.
Obviously, one might also try different twists that already induce an
asymmetry among directions, as in the old paper of Klinkhamer and van
Baal~\cite{Klinkhamer:1983dj}. There is a huge number of possibilities.
\end{enumerate}

%% file: acknowledgments.tex
\section*{Acknowledgments}
The author has benefitted over the years from conversations 
with Margarita Garc\'{\i}a P\'erez and Masanori Okawa on questions 
related to the subject matter of this paper.
The author wants to thank Mithat \"Unsal for pointing us to very relevant
previous publications.
This work is partially supported by the Spanish Research Agency
(Agencia Estatal de Investigaci\'on) through the grant IFT Centro de
Excelencia Severo Ochoa CEX2025-001574-S, funded by 
MICIU/AEI/10.13039/501100011033, and, partially, by the
grant PID2024-160152NB-I00, funded by MCIN/AEI/10.13039/501100011033.
The research  presented in
this publication falls within the Severo Ochoa research line Quantum
Matter and Fields. It
is also partially supported under HADRON-2030 funded by the European
Union's Horizon
Europe research and innovation programme under Grant Agreement No.
101292522.
During the preparation of this work
the author used Claude (Anthropic) for assistance in checking derivations,
drafting parts of the text and compiling the bibliography.

%% file: appendixA.tex
\appendix

\section{Explicit construction of $\Omega$ and $\mathbf{S}_\mu$}
\label{appendixA}
In this appendix we give the explicit construction for two
cases: the 2-dimensional case and the 4-dimensional case with symmetric
twist. In both cases we use the choice of $\Gamma(n)$ given in
Eq.~\eqref{Gammanchoice}, for which the phases $\omega_\mu(n)$ are given
by Eq.~\eqref{omegaexplicit}.

\subsection{Two dimensions}
In two dimensions we call $n_{01}=k$, which is an integer co-prime with
$N$. In the fundamental representation Eq.~\eqref{omegaexplicit} gives
$\omega_0(n)=2\pi k n_1/N$ and $\omega_1(n)=0$. Hence
$\tilde{\Gamma}_0=\mathbf{P}_0\otimes\mathbf{S}_0$ and
$\tilde{\Gamma}_1=\II\otimes\mathbf{S}_1$, with
\bea
(\mathbf{S}_0)_{n_1 m_1}&=& e^{ 2 \pi i k n_1/N}\, \delta(n_1,m_1)\\
(\mathbf{S}_1)_{n_1 m_1}&=& \delta(m_1, n_1+1)
\eea
If the matter fields are periodic in a lattice of size $L_0\times
L_1$, this choice requires both $L_0$ and $L_1$ to be multiples of
$N$. For $L_1=N$ the matrices $\mathbf{S}_\mu$ are themselves a pair of
$N\times N$ twist eaters, satisfying the same commutation relation as
the $\Gamma_\mu^*$. Hence, $\Omega$ is trivial and there is a single
block.

\subsection{Four dimensions with symmetric twist}
Now we describe the $d=4$ case with symmetric twist,
Eq.~\eqref{symmtwist}, with $k$ co-prime with $\hL=\sqrt{N}$. We first
consider the case $L_\mu=\hL$ and comment on the case $L_\mu=l_\mu\hL$
at the end. The explicit expression of $\Omega$ depends both on the
specific form of the twist-eater solution and on the choice of the
$\Gamma(n)$ matrices. For the latter we stick to the choice made in
Eq.~\eqref{Gammanchoice}. To express the result in a convenient way
let us introduce some notation. We define two $\hL\times \hL$ matrices
$\tQ$ and $\tP$ as follows
\be
\tQ(n,m)=e^{2 \pi i k n /\hL}\, \delta(n,m) \quad ; \quad
\tP(n,m)=\delta(m, n+1)
\ee
with $n,m$ integers modulo $\hL$. They are the 't~Hooft clock and shift
matrices~\cite{\TWISTTWO}, and satisfy
\be
\tP \tQ =z\, \tQ \tP\ , \qquad \tQ^{\hL}=\tP^{\hL}=\II
\ee
where $z=e^{2 \pi i k /\hL}$. We will refer to
the same matrices acting on the $i$-th spatial coordinate $n_i$ as $\tQ_i$, $\tP_i$, and
use the bold symbol $\mathbf{P}_0$, introduced in
section~\ref{sec:matter}, for the shift in the time direction. Using
this notation and Eq.~\eqref{omegaexplicit}, the matrices
$\tilde{\Gamma}_\mu$ of Eq.~\eqref{tildegamma} become
\bea
\nonumber
\tilde{\Gamma}_0&=&\mathbf{P}_0 \otimes\tQ_1 \otimes \tQ_2 \otimes \tQ_3
\ \equiv\ \mathbf{P}_0 \otimes \mathbf{S}_0 \\
\label{tildeGammaexplicit}
\tilde{\Gamma}_1&=&\II\otimes \tP_1 \otimes \tQ_2 \otimes
\tQ_3\ \equiv\ \II\otimes \mathbf{S}_1\\
\nonumber
\tilde{\Gamma}_2&=&\II\otimes\II\otimes \tP_2 \otimes
\tQ_3\ \equiv\ \II\otimes \mathbf{S}_2\\
\nonumber
\tilde{\Gamma}_3&=&\II\otimes\II\otimes\II\otimes\tP_3
\ \equiv\ \II\otimes \mathbf{S}_3
\eea
Notice that $\mathbf{S}_\mu^{\hL}=\II$. For the time direction one can
simply use $L_0=l_0\hL$ with any integer $l_0\ge 1$.

As mentioned in section~\ref{sec:matter}, the matrices $\mathbf{S}_\mu$
act on the spatial volume, and are $N^{3/2}\times N^{3/2}$ matrices.
They satisfy the same commutation relations as the complex conjugate of
the twist eaters, which are $N\times N$ matrices. One possible choice
of the latter is
\bea
\nonumber
\Gamma_0^*&=&\tQ\, \tQ'\\
\label{twisteatersexplicit}
\Gamma_1^*&=& \zeta\, \tQ\, \tQ'\, \tP'\\
\nonumber
\Gamma_2^*&=&\tQ\, \tP' \\
\nonumber
\Gamma_3^*&=&\tP
\eea
where primed and unprimed operators act on different
$\hL$-dimensional spaces and hence commute (we avoided using tensor
product symbols here). The complex number $\zeta$ is equal to 1 for
odd values of $\hL$ and equal to $e^{-i \pi k/\hL}$ for even values.
Its purpose is to guarantee that $(\Gamma_\mu^*)^{\hL}=\II$. Indeed,
$(\tQ'\tP')^{\hL}=z^{\hL(\hL-1)/2}\,\II=(-1)^{k(\hL-1)}\,\II$, and for
even $\hL$ the integer $k$ is odd. Since the irreducible representation
of the twist algebra is unique up to equivalence~\cite{\TWISTEATERSSONE,
\TWISTEATERSTWO,Gonzalez-Arroyo:1997ugn}, any other choice is related to
this one by a change of basis and by multiplication of each
$\Gamma_\mu^*$ by a phase ($\hL$-th root of unity, once the condition
$(\Gamma_\mu^*)^{\hL}=\II$ is imposed).

We immediately see that we can identify $\tQ$ and $\tP$ in the
expression of the twist eaters with $\tQ_3$ and $\tP_3$. Then, the
relation $\mathbf{S}_\mu=\Omega(\Gamma_\mu^*\otimes D_\mu)\Omega^\dagger$
reduces to the following conditions on the space of the first two
spatial coordinates
\bea
\nonumber
\tQ_1 \otimes \tQ_2 &=&\Omega\, (\tQ'\otimes D_0)\, \Omega^\dagger \\
\label{conds}
\tP_1 \otimes \tQ_2 &=&\Omega\, ( \zeta\, \tQ' \tP'\otimes D_1)\,
\Omega^\dagger \\
\nonumber
\II\otimes \tP_2 &=&\Omega\, ( \tP'\otimes D_2)\, \Omega^\dagger
\eea
together with $D_3=\II$. Here $\Omega$ is an $N\times N$ unitary
matrix, mapping the space of $(n_1,n_2)$ onto the tensor product of the
primed space and an $\hL$-dimensional space on which the $D_\mu$ act.
From the definition it follows that the $D_\mu$ matrices are unitary,
commute with one another, and their $\hL$-th power is equal to the
identity. Hence, they can be simultaneously diagonalised, and their
eigenvalues are $\hL$-th roots of unity.

From here we can deduce the form of $\Omega$ and of the diagonal
matrices $D_\mu$. We can start by imposing $D_0=D_1=\II$, but we will
see that $D_2$ comes out different from the identity. Its value
follows from multiplying the third relation in Eq.~\eqref{conds} by the
adjoint of the second and by the first one:
\be
\label{casimirA}
\tP_2\, \tP_1^\dagger\, \tQ_1=\zeta^*\,  \Omega\, (\II\otimes D_2)\,
\Omega^\dagger
\ee
The matrix on the left-hand side commutes with all the spatial matrices
$\mathbf{S}_\mu$. It plays the role of the Casimirs introduced in
section~\ref{sec:matter}, and $\Omega$ is the matrix that diagonalises it.
It is also clear that, in a suitable basis, the $\hL\times \hL$ matrix
$D_2$ can be identified with a clock matrix $\tQ''$, acting on a third
$\hL$-dimensional space. For each eigenvalue $e^{2 \pi i k m/\hL}$ of
$D_2$ there is a subspace $\mathcal{H}_m$, on which $\tP'$ and $\tQ'$
act.

Let us first characterize the elements of $\mathcal{H}_m$. We consider a
function of the first spatial coordinate $n_1$, $\psi_m(n_1)$, such that
\be
\tP_1^\dagger\, \tQ_1\, \psi_m = \zeta^*\, e^{2 \pi i k m/\hL}\,
\psi_m
\ee
Then, the space $\mathcal{H}_m$ is given by all vectors of the form
$\psi_m(n_1)\chi(n_1+n_2)$, where $\chi$ is an arbitrary function of its
argument. Indeed, on these vectors the left-hand side of
Eq.~\eqref{casimirA} acts as $\tP_1^\dagger\tQ_1$ on $\psi_m$. It is
then clear that $\tP'$ and $\tQ'$ act on the function $\chi$, and one
sees that $m'=n_1+n_2 \bmod \hL$, where $m'$ is the label of the
eigenvalues of $\tQ'$. Using the previous result, and after proper
normalization, we can write
\be
\label{Omegaexplicit}
\Omega(n_1,n_2; m, m')= \frac{1}{\sqrt{\hL}}\,
e^{2\pi i k m m'/\hL}\, \delta(m',n_1+n_2)\, \psi_m(n_1)
\ee
where $\delta$ is understood modulo $\hL$. The phase $e^{2\pi i k
m m'/\hL}$ guarantees that $D_1=\II$ (without it one would get
$D_2=\II$ and $D_1=e^{-2\pi i k m/\hL}$ on $\mathcal{H}_m$, which is
an equivalent choice). To complete the result we give the expression
of $\psi_m(n_1)$:
\be
\label{psimexplicit}
 \psi_m(n_1)= \zeta^{\,n_1}\, \exp\Big\{\frac{i \pi
 k}{\hL}\,n_1(n_1-1-2m)\Big\}
\ee
which is periodic in $n_1$ with period $\hL$. With these choices
$D_0=D_1=D_3=\II$ and $D_2=\mathrm{diag}(e^{2\pi i k m/\hL})$, with
$m=0,\ldots,\hL-1$.

Now let us remove the restrictions that we have made. First, we have
fixed the values of the matrices $D_\mu$. As explained in
section~\ref{sec:matter}, only the products of the $D_\mu$ associated to
Casimirs, as in Eq.~\eqref{casimirA}, are invariant. The phases of each
$D_\mu$ can be changed by values in $\mathbb{Z}_{\hL}$ by rotating in
the space of the twist eaters (see Eq.~\eqref{absorb} and
appendix~\ref{app:dynamical}). For example, conjugating with
$(\tP\,\tP'^{\dagger})^p$ multiplies $\Gamma_2^*$ by $z^{p}$ and leaves
the other twist eaters invariant. Hence, the value of $D_2$ can be
changed without affecting the remaining $D_\mu$. In particular, all the
$\hL$ blocks give the same reduced Wilson-Dirac operator,
Eq.~\eqref{Dk}, up to a change of basis in the space of the twist
eaters.

Finally, we can go back to general space-time sizes $L_\mu=l_\mu
\hL$ for arbitrary positive integer values of $l_\mu$. The eigenvalues
of the matrices $D_\mu$ (and of $\mathbf{P}_0$ in the time direction)
then contain an additional phase $e^{i k_\mu}=e^{2 \pi i
j_\mu/(l_\mu \hL)}$, where $0\le j_\mu < l_\mu$ are integers. These are
the Bloch momenta $k\in\mathcal{B}$ of section~\ref{sec:observables},
which cannot be absorbed into the twist eaters.

%% file: appendix_dynamical.tex
\section{The fermionic determinant of the reduced model}
\label{app:dynamical}

In this appendix we give the technical details behind
Eqs.~\eqref{absorb} and \eqref{detbox}. We use the symmetric twist with $k$
coprime with $\hL$, and twist eaters normalized as $\Gamma_\mu^{\hL}=\II$.

\subsection{Absorption of the Bloch phases}
From the commutation relations~\eqref{commrels} one gets
\be
\Gamma_\nu^*\,\Gamma_\mu^*\,\Gamma_\nu^{*\,\dagger}=
e^{2\pi i n_{\mu\nu}/N}\,\Gamma_\mu^*
\ee
Hence, for $\Omega=\prod_\nu (\Gamma_\nu^*)^{a_\nu}$ with integer $a_\nu$,
\be
\Omega\,\Gamma_\mu^*\,\Omega^\dagger=\exp\Big\{\frac{2\pi i}{N}\sum_\nu
n_{\mu\nu}a_\nu\Big\}\,\Gamma^*_\mu=
\exp\Big\{\frac{2\pi i k}{\hL}\sum_\nu \epsilon_{\mu\nu}a_\nu\Big\}\,\Gamma^*_\mu
\ee
where $\epsilon_{\mu\nu}=1$ for $\nu>\mu$, $-1$ for $\nu<\mu$ and $0$
for $\nu=\mu$. The antisymmetric integer matrix $\epsilon$ has Pfaffian
$\epsilon_{01}\epsilon_{23}-\epsilon_{02}\epsilon_{13}+\epsilon_{03}\epsilon_{12}=1$,
and therefore determinant one. Hence, it is invertible over the
integers. Given $p_\mu=2\pi j_\mu/\hL$, the equation $k\,\epsilon\, a = j
\bmod \hL$ has the solution $a=\bar k\,\epsilon^{-1}j$, where $\bar k k=1
\bmod \hL$. This proves Eq.~\eqref{absorb} for all phases in
$\mathbb{Z}_{\hL}^4$. The same argument shows that $\det\mathcal{D}(U)$ is
invariant under $U_\mu\rightarrow z_\mu U_\mu$ for $z_\mu\in
\mathbb{Z}_{\hL}$, since $z_\mu U_\mu\otimes\Gamma_\mu^*=(\II\otimes\Omega)
(U_\mu\otimes\Gamma^*_\mu)(\II\otimes\Omega^\dagger)$. For a general
element of $\mathbb{Z}_N$ the phase cannot be absorbed. The reason is that
it changes the value of the Casimirs $(\Gamma^*_\mu)^{\hL}$, which label
inequivalent representations of the twist algebra.

\subsection{Block structure in the $\hL^4$ box}
In the $\chi$ basis the transporters are $U_\mu\otimes\tilde\Gamma_\mu$,
with $\tilde\Gamma_\mu(n,m)=\delta(m,n+\hat\mu)e^{i\omega_\mu(n)}$ and
$\omega_\mu(n)=\frac{2\pi k}{\hL}\sum_{\nu>\mu}n_\nu$ for our choice of
$\Gamma(n)$. These phases are periodic with period $\hL$, and
$\tilde\Gamma_\mu^{\hL}=\II$, since $\omega_\mu(n)$ does not depend on
$n_\mu$. The $N^2\times N^2$ matrices $\tilde\Gamma_\mu$ satisfy the twist
algebra of the $\Gamma^*_\mu$. Hence, they decompose as
$\tilde\Gamma_\mu=\Omega(\Gamma^*_\mu\otimes D_\mu)\Omega^\dagger$, with
$D_\mu$ diagonal $N\times N$ matrices. Comparing $\hL$-th powers gives
$D_\mu^{\hL}=\II$, so that the eigenvalues of $D_\mu$ are of the form $e^{i
p_\mu}$ with $p_\mu\in\frac{2\pi}{\hL}\mathbb{Z}$. The Wilson-Dirac
operator in the box is then unitarily equivalent to the direct sum of $N$
copies of $\mathcal{D}(U)$ with $\mathcal{W}_\mu\to e^{i
p_\mu}\mathcal{W}_\mu$. By the previous subsection, all of them are
unitarily equivalent to $\mathcal{D}(U)$, which proves Eq.~\eqref{detbox}.

\subsection{Hopping parameter expansion}
It is instructive to check Eq.~\eqref{detbox} in the hopping parameter
expansion, since this makes explicit which quark loops are being
reproduced. Writing $\mathcal{D}=\frac{1}{2\kappa}(\II-\kappa
\mathcal{H})$, one has
\be
\frac{1}{N}\log\det\mathcal{D}= 4N\log\frac{1}{2\kappa}-\sum_{l\ge 1}
\frac{\kappa^l}{l}\sum_{\gamma\, :\, |\gamma|=l}
\TR\big(X(\gamma)\big)\, \frac{1}{N}\TR\big(U(\gamma)\big)\,
\TR\big(\Gamma^*(\gamma)\big)
\ee
where the sum runs over all sequences of $l$ oriented directions
(lattice paths starting at the origin), $X(\gamma)$ is the
corresponding ordered product of the spin factors $(\II\pm\gamma_\mu)$,
and $U(\gamma)$, $\Gamma^*(\gamma)$ are the ordered products of the
$U_\mu$ and of the $\Gamma^*_\mu$ along the path. For the symmetric
twist, $\TR(\Gamma^*(\gamma))$ vanishes unless the endpoint of the path is
a multiple of $\hL$ in every direction, i.e. unless the path is closed on
the torus of size $\hL^4$. On the other hand, for such paths the gauge
field of the box gives
\be
V(\gamma)=\frac{1}{N}\TR\big(\Gamma^*(\gamma)\big)\ U(\gamma)
\ee
The derivation is identical to the one given in section~\ref{sec:tek} for closed
loops, and uses $\Gamma(\hL w)=\II$ for integer vectors $w$. Hence, the previous
expression coincides term by term with the hopping expansion of
$\frac{1}{\V}\log\det D_{\mathrm{box}}$, which is a sum over closed paths
on the torus starting at a given point. The result does not depend on
the starting point because of the translation invariance (modulo
gauge transformations) of the gauge field. Paths which wind around
the torus give rise to the Polyakov-type loops discussed in
section~\ref{sec:dyn_sym}.

%% file: appendix_observables.tex
\section{Hopping parameter derivation of the formula for $s$-point functions}
\label{app:observables}

In this appendix we give an alternative derivation of Eq.~\eqref{npoint}, based on the hopping parameter expansion. Consider valence quarks
propagating in a periodic box of size $L_\mu=l_\mu\hL$ in the background
of the gauge field $V_\mu(n)=\Gamma(n)U_\mu\Gamma^\dagger_\mu\Gamma^\dagger(n)$.
The single quark loop contribution to the correlation function of $s$
bilinears located at points $x_1,\ldots,x_s$ is
\be
C(x_1,\ldots,x_s)=\TR\Big(\gamma_{A_1} \mathcal{S}(x_1,x_2)\,\gamma_{A_2}\,
\mathcal{S}(x_2,x_3)\cdots \gamma_{A_s}\, \mathcal{S}(x_s,x_1)\Big)
\ee
where $\mathcal{S}(x,y)$ is the quark propagator in the box and the
trace is over spinor and colour indices. We omit the overall sign due
to the fermion loop, which is included in Eq.~\eqref{npoint}. The gauge field is invariant under translations by
one lattice spacing up to a constant gauge transformation,
$V_\nu(n+\hat\mu)=\Gamma_\mu V_\nu(n)\Gamma_\mu^\dagger$. Hence, $C$ only
depends on the differences of positions, and we may set $x_1=0$. We now
use the hopping parameter expansion of the propagator,
\be
\mathcal{S}(x,y)=2\kappa\sum_{\gamma:\,x\rightarrow y}\kappa^{|\gamma|}\,
X(\gamma)\, V(\gamma)
\ee
where the sum runs over lattice paths in the box going from $x$ to $y$,
$|\gamma|$ is the length of the path, $X(\gamma)$ the ordered product of
the spin factors $(\II\pm\gamma_\mu)$ and $V(\gamma)$ the ordered product of
gauge links along the path. Let $\gamma_j$ be the path going from $x_j$
to $x_{j+1}$ (with $x_{s+1}\equiv x_1$) and $d_j$ its displacement, so that
$x_j=\sum_{i<j}d_i$. The Fourier transform in $x_2,\ldots,x_s$ produces the
factor
\be
\exp\Big\{-i\sum_j p^{(j)}\cdot x_j\Big\}=\prod_j e^{i P^{(j)}\cdot d_j}
\ee
where we used momentum conservation, $\sum_{j>i}p^{(j)}=-P^{(i)}$. The colour
trace involves the closed path $\mathcal{C}=\gamma_1\circ\cdots\circ\gamma_s$,
which is closed on the box. As shown in appendix~\ref{app:dynamical},
$\TR(V(\mathcal{C}))=\frac{1}{N}\TR(U(\mathcal{C}))\TR(\Gamma^*(\mathcal{C}))=
\frac{1}{N}\TR(\mathcal{W}(\mathcal{C}))$, where
$\mathcal{W}(\mathcal{C})$ is the ordered product of the matrices
$\mathcal{W}_\mu$ (or $\mathcal{W}^\dagger_\mu$) along the path. Thus
\be
G=\frac{(2\kappa)^s}{N}\sum_{\gamma_1,\ldots,\gamma_s}\ \prod_j
\kappa^{|\gamma_j|} e^{i P^{(j)}\cdot d_j}\
\TR\Big(\gamma_{A_1} X(\gamma_1)\gamma_{A_2}X(\gamma_2)\cdots\Big)\,
\TR\Big(\mathcal{W}(\gamma_1)\mathcal{W}(\gamma_2)\cdots\Big)
\ee
with the constraint that $\mathcal{C}$ is closed on the box,
$\sum_j d_j\in \oplus_\mu L_\mu\mathbb{Z}$. Now we can drop this
constraint. Paths which are not closed modulo $\hL$ give a vanishing
contribution because $\TR(\Gamma^*(\mathcal{C}))=0$. Paths which close modulo
$\hL$ but not modulo $L_\mu$ are removed by inserting the projector
\be
\frac{1}{|\mathcal{B}|}\sum_{k\in\mathcal{B}} e^{i k\cdot \sum_j d_j}=
\begin{cases} 1 & \mathrm{if}\ \sum_j d_j \in \oplus_\mu L_\mu\mathbb{Z}\\
0 & \mathrm{otherwise}\end{cases}
\qquad \mathrm{for}\ \textstyle\sum_j d_j\in\hL\mathbb{Z}^4
\ee
After this, the sums over the paths $\gamma_j$ are unconstrained and
factorize. Each of them reconstructs the hopping parameter expansion of the
reduced propagator,
\be
S(k+P^{(j)})=2\kappa\sum_{\gamma}\kappa^{|\gamma|}\,e^{i(k+P^{(j)})\cdot d(\gamma)}\,
X(\gamma)\otimes \mathcal{W}(\gamma)
\ee
which is the expansion of $\mathcal{D}^{-1}(k+P^{(j)})$ in Eq.~\eqref{Dk}. This
reproduces Eq.~\eqref{npoint}, and makes explicit its interpretation in terms
of quark loops in the box. Since the derivation holds order by order in the
hopping parameter for every configuration of the $U_\mu$, the result is
valid for any $\kappa$ inside the radius of convergence. It extends to all
$\kappa$ by analytic continuation, as long as the propagators exist.
Products of several quark loops, which appear in disconnected
contributions or in four-point functions, are treated in the same way,
loop by loop.

%% file: appendix_neq4.tex
\section{Reduction of the $\mathcal{N}=4$ lattice action}
\label{app:neq4}

In this appendix we derive the reduced action of
section~\ref{sec:neq4}. By translation invariance it is enough to evaluate
the action density at $n=0$. Eq.~\eqref{N4periodic} gives, for any field,
$f(e_a)=\Gamma_af(0)\Gamma_a^\dagger$ and
$f(-e_a)=\Gamma_a^\dagger f(0)\Gamma_a$. Inverting
Eq.~\eqref{N4variables}, we have
$V_a(0)=U_a\Gamma_a^\dagger$, $\bar V_a(0)=\Gamma_aU_a^\dagger$,
$\psi_a(0)=\hat\psi_a\Gamma_a^\dagger$ and
$\chi_{ab}(0)=\Gamma_a\Gamma_b\hat\chi_{ab}$. We will also use
$\Gamma_a^\dagger\Gamma_b^\dagger=z_{ab}\,\Gamma_b^\dagger\Gamma_a^\dagger$,
which follows from the twist algebra.
Notice that $\hat\chi_{ba}=-z_{ab}\hat\chi_{ab}$. Antisymmetric variables
can be obtained by including a factor $z_{ab}^{1/2}$ in the definition, as
done in Ref.~\cite{Unsal:2005us}.

The field strength becomes
\be
F_{ab}(0)=U_a\Gamma_a^\dagger\Gamma_aU_b\Gamma_b^\dagger\Gamma_a^\dagger-
U_b\Gamma_b^\dagger\Gamma_bU_a\Gamma_a^\dagger\Gamma_b^\dagger=
\big(U_aU_b-z_{ab}U_bU_a\big)\Gamma_b^\dagger\Gamma_a^\dagger=
\hat{F}_{ab}\,\Gamma_b^\dagger\Gamma_a^\dagger
\ee
so that $\Tr(\bar{F}_{ab}F_{ab})=\Tr(\hat{F}_{ab}\hat{F}^\dagger_{ab})$.
Similarly, $V_a(0)\bar V_a(0)=U_aU_a^\dagger$ and
$\bar{V}_a(-e_a)V_a(-e_a)=\Gamma_a^\dagger\bar V_a(0)V_a(0)\Gamma_a=U_a^\dagger U_a$,
which gives the second term of Eq.~\eqref{SbN4red}.

For the fermionic terms we get
\be
\mathcal{D}_a\psi_b(0)=U_a\hat\psi_b\Gamma_b^\dagger\Gamma_a^\dagger-
\hat\psi_bU_a\Gamma_a^\dagger\Gamma_b^\dagger=\big(U_a\hat\psi_b-z_{ab}\,\hat\psi_bU_a\big)
\Gamma_b^\dagger\Gamma_a^\dagger
\ee
Antisymmetrizing in $a,b$ and using $z_{ba}=z^*_{ab}$,
\be
\mathcal{D}_{[a}\psi_{b]}(0)=\Big(U_a\hat\psi_b+\hat\psi_aU_b-z_{ab}
\big(U_b\hat\psi_a+\hat\psi_bU_a\big)\Big)\Gamma_b^\dagger\Gamma_a^\dagger
\ee
Multiplying by $\chi_{ab}(0)=\Gamma_a\Gamma_b\hat\chi_{ab}$ and taking the
trace, the twist matrices cancel. In the same way,
$\bar{\mathcal{D}}_a\psi_a(0)=\hat\psi_aU_a^\dagger-U_a^\dagger\hat\psi_a$.
This proves Eq.~\eqref{SfN4red}.

For the closed term, we need
$\bar V_c(-e_c)=U_c^\dagger\Gamma_c$,
$\chi_{de}(e_a+e_b)=\Gamma_a\Gamma_b\Gamma_d\Gamma_e\hat\chi_{de}\Gamma_b^\dagger
\Gamma_a^\dagger$,
$\chi_{de}(-e_d-e_e)=\hat\chi_{de}\Gamma_d\Gamma_e$ and
$\bar V_c(e_a+e_b)=\Gamma_a\Gamma_b\Gamma_cU_c^\dagger\Gamma_b^\dagger\Gamma_a^\dagger$.
Since $a,b,c,d,e$ is a permutation of $1,\ldots,5$, the products
$\Gamma_c\Gamma_a\Gamma_b\Gamma_d\Gamma_e$ and
$\Gamma_d\Gamma_e\Gamma_a\Gamma_b\Gamma_c$ are proportional to the identity.
This gives
\be
\bar{\mathcal{D}}_c\chi_{de}(0)=\Big(\phi^{(1)}_{abcde}\,U_c^\dagger\hat\chi_{de}-
\phi^{(2)}_{abcde}\,\hat\chi_{de}U_c^\dagger\Big)\Gamma_b^\dagger\Gamma_a^\dagger
\ee
and, multiplying by $\chi_{ab}(0)$ and taking the trace,
Eq.~\eqref{SclosedN4red}. The two phases are related by
$\phi^{(1)}_{abcde}=z_{ad}z_{ae}z_{bd}z_{be}\,\phi^{(2)}_{abcde}$.